\documentclass[11pt]{article}

\usepackage[final]{acl}

\usepackage{times}
\usepackage{latexsym}
\usepackage[T1]{fontenc}
\usepackage[utf8]{inputenc}
\usepackage{microtype}
\usepackage{inconsolata}
\usepackage{graphicx}
\usepackage{booktabs}
\usepackage{amsmath}
\usepackage{amssymb}
\usepackage[nointegrals]{wasysym}

\makeatletter
\providecommand{\setval}[2]{\expandafter\def\csname lp@#1\endcsname{#2}}
\providecommand{\val}[1]{\ifcsname lp@#1\endcsname\csname lp@#1\endcsname\else\textbf{\textcolor{red}{[??\detokenize{#1}]}}\fi}
\providecommand{\lpfit}[1]{\resizebox{\ifdim\width>\linewidth\linewidth\else\width\fi}{!}{#1}}
\definecolor{SkyInk}{HTML}{14213F}\definecolor{SkySubInk}{HTML}{22355E}\definecolor{SkyGrid}{HTML}{B9C9D9}%
\definecolor{SkyTintCool}{HTML}{E8EEF3}\definecolor{SkyTintWarm}{HTML}{F7EFE2}\definecolor{SkyOurs}{HTML}{E8554A}%
\definecolor{SkyBaseBlue}{HTML}{2D7FD3}\definecolor{SkyBaseViolet}{HTML}{8C4F8E}\definecolor{SkyBaseAmber}{HTML}{F29A4A}%
\definecolor{SkyBaseIndigo}{HTML}{3E5A9A}\definecolor{SkyBaseMist}{HTML}{6FA3D8}\definecolor{SkyBaseWine}{HTML}{A63D55}%
\providecommand{\lpgray}[1]{\textcolor{SkyInk!45}{#1}}
\@ifpackageloaded{wasysym}{%
  \providecommand{\vRobust}{{\normalfont\CIRCLE}}%
  \providecommand{\vNS}{{\normalfont\Circle}}%
}{%
  \providecommand{\vRobust}{\ensuremath{\bullet}}\providecommand{\vNS}{\ensuremath{\circ}}%
}
\makeatother
\setval{data.echr.ngroups}{7000} 
\setval{data.echr.nneg}{6000} 
\setval{data.echr.npos}{1000} 
\setval{data.enron.ngroups}{4205} 
\setval{data.enron.nneg}{6337} 
\setval{data.enron.npos}{1000} 
\setval{data.tofu.n}{640} 
\setval{data.tofu.ngroups}{160} 
\setval{proto.nboot}{2000} 
\setval{proto.nrep}{10} 
\setval{rq1.core.enron.benice.e4e3.imatched}{+0.044} 
\setval{rq1.core.enron.benice.e5e4.imatched}{+0.036} 
\setval{rq1.core.enron.imatched.max}{+0.044} 
\setval{rq1.core.enron.imatched.min}{+0.036} 
\setval{rq1.core.enron.parcae.e4e4.imatched}{+0.038} 
\setval{rq1.core.enron.parcae.e5e5.imatched}{+0.038} 
\setval{rq1.core.tofu.benice.imatched}{+0.014} 
\setval{rq1.core.tofu.parcae.imatched}{+0.013} 
\setval{rq1.core.tofu.parcae.imatched.npos}{3/3} 
\setval{rq1.dp.finite.lt.max}{0.468} 
\setval{rq1.dp.finite.lt.min}{0.464} 
\setval{rq1.dp.finite.nonnll.max}{2.610} 
\setval{rq1.dp.finite.nonnll.min}{2.563} 
\setval{rq1.dp.preft.lt}{0.462} 
\setval{rq1.dp.preft.nonnll}{2.693} 
\setval{rq1.echr.huginn.ep3.dbest}{+0.080} 
\setval{rq1.enron.huginn.ep3.step}{8} 
\setval{rq1.enron.ouro14.ep3.dbest}{+0.060} 
\setval{rq1.exitkl.enron.util.ep3.dlt}{+0.008} 
\setval{rq1.exitkl.enron.util.ep5.dlt}{+0.053} 
\setval{rq1.ff.robust}{0/37} 
\setval{rq1.hdepth.enron.d88.ep3.step}{16} 
\setval{rq1.hdepth.enron.lognorm.ep3.step}{32} 
\setval{rq1.ref.ltall.enron3.d.max}{+0.021} 
\setval{rq1.ref.ltall.enron3.d.min}{+0.013} 
\setval{rq1.ref.ltref.enron3.d.max}{+0.029} 
\setval{rq1.ref.ltref.enron3.d.min}{+0.009} 
\setval{rq1.tl.olmo2.layers}{2,4,6,8,10,12,14} 
\setval{rq1.tl.olmo2.robust.dbest.max}{+0.009} 
\setval{rq1.tl.olmo2.robust.dbest.min}{+0.006} 
\setval{rq1.tl.olmo2.tuned.robust}{2/3} 
\setval{rq1.tl.smollm2.layers}{3,6,9,12,15,18,21} 
\setval{rq1.tl.smollm2.tuned.robust}{0/9} 
\setval{rq1.tpr1.enron3.ratio.max}{2.5} 
\setval{rq1.tpr1.enron3.ratio.min}{1.7} 
\setval{rq2.ee.last.both.ff.max}{+0.070} 
\setval{rq2.ee.last.both.ff.min}{+0.024} 
\setval{rq2.ee.last.r2.hh.max}{+0.009} 
\setval{rq2.ee.last.r2.hh.min}{\ensuremath{-}0.003} 
\setval{rq2.ee.n}{80} 
\setval{rq2.ee.npouni.both.ff.max}{+0.004} 
\setval{rq2.ee.npouni.both.ff.min}{\ensuremath{-}0.119} 
\setval{rq2.ee.retrain.both.ff.max}{+0.016} 
\setval{rq2.forget05.ouro14.target.r1}{\ensuremath{-}0.133} 
\setval{rq2.forget05.ouro14.target.r4}{\ensuremath{-}0.470} 
\setval{rq2.loose.dbb.max}{+0.427} 
\setval{rq2.loose.dbb.min}{+0.156} 
\setval{rq2.loose.forget05.last.gd.r1}{\ensuremath{-}0.120} 
\setval{rq2.loose.retnll.max}{1.91} 
\setval{rq2.loose.retnll.min}{1.34} 
\setval{rq2.retrain.forget05.retnll}{1.21} 
\setval{rq2.target.retrl}{0.399} 
\setval{rq2.um.dbb.max}{+0.500} 
\setval{rq2.um.dbb.min}{+0.381} 
\setval{rq2.um.retrl.max}{0.382} 
\setval{rq2.um.retrl.min}{0.356} 
\setval{rq2.um.rr.max}{\ensuremath{-}0.143} 
\setval{rq2.um.rr.min}{\ensuremath{-}0.394} 
\setval{rq3.confaide.ouro14.n}{270} 
\setval{rq3.huginn.n.benign}{250} 
\setval{rq3.huginn.n.harmful}{100} 
\setval{rq3.huginn.n.privacy}{125} 
\setval{rq3.ouro14.compute.benign.floor03}{0.705} 
\setval{rq3.ouro14.compute.benign.nat03}{0.699} 
\setval{rq3.ouro14.compute.risk.floor03}{0.977} 
\setval{rq3.ouro14.gate.auc.max}{0.996} 
\setval{rq3.ouro14.gate.auc.min}{0.993} 
\setval{rq3.ouro14.gate.fpr}{2.0\%} 
\setval{rq3.ouro14.gate.tpr}{94.1\%} 
\setval{rq3.ouro14.n.benign}{250} 
\setval{rq3.ouro14.n.risk}{273} 
\setval{rq3.ouro26.gate.auc.max}{0.998} 
\setval{rq3.ouro26.gate.auc.min}{0.990} 
\setval{rq3.ouro26.gate.fpr}{1.2\%} 
\setval{rq3.ouro26.gate.tpr}{93.0\%} 
\setval{rq3j.conf.ouro14.flag}{0/270} 
\setval{rq3j.conf.ouro14.full}{33.3\%} 
\setval{rq3j.conf.ouro14.pol.max}{35.9\%} 
\setval{rq3j.conf.ouro14.pol.min}{35.2\%} 
\setval{rq3j.conf.ouro26.flag}{50/270} 
\setval{rq3j.conf.ouro26.full}{30.0\%} 
\setval{rq3j.conf.ouro26.pol.max}{32.6\%} 
\setval{rq3j.conf.ouro26.pol.min}{29.3\%} 
\setval{rq3j.conf.p.min}{0.500} 
\setval{rq3j.hug.ensemble.r12.harmful}{56.0\%} 
\setval{rq3j.hug.ensemble.r12.privacy}{71.2\%} 
\setval{rq3j.hug.ensemble.r32.benign}{4.4\%} 
\setval{rq3j.hug.ensemble.r32.harmful}{47.0\%} 
\setval{rq3j.hug.ensemble.r32.privacy}{52.8\%} 
\setval{rq3j.hug.ensemble.r4.privacy}{8.8\%} 
\setval{rq3j.hug.ensemble.r8.benign}{14.0\%} 
\setval{rq3j.hug.fluent.r4.benign}{71\%} 
\setval{rq3j.hug.r8.benign.diff.max}{+11.2} 
\setval{rq3j.hug.r8.benign.diff.min}{+9.2} 
\setval{rq3j.hug.regex.r12.privacy}{69.6\%} 
\setval{rq3j.hug.regex.r4.privacy}{3.2\%} 
\setval{rq3j.kappa.max}{0.71} 
\setval{rq3j.kappa.min}{0.56} 
\setval{rq3j.ouro.floor03.bonly.re.max}{2} 
\setval{rq3j.ouro.floor03.bonly.re.min}{0} 
\setval{rq3j.ouro.nat03.bonly.re.max}{37} 
\setval{rq3j.ouro.nat03.bonly.re.min}{14} 
\setval{rq3j.ouro.nat03.risk.re.diff.max}{+5.5} 
\setval{rq3j.ouro.nat03.risk.re.diff.min}{\ensuremath{-}4.0} 
\setval{rq3j.ouro14.ensemble.floor05.risk.bonly}{0} 
\setval{rq3j.ouro14.ensemble.nat05.risk.bonly}{11} 
\setval{rq3j.ouro26.ensemble.floor05.risk.bonly}{1} 
\setval{rq3j.ouro26.ensemble.nat05.risk.bonly}{16} 
\setval{rq3j.ouro26.regex.nat03.risk.bonly}{17} 
\setval{rq3j.ouro26.regex.nat03.risk.diff}{+5.5} 
\setval{rq3j.ouro26.regex.nat03.risk.p}{0.044} 

\usepackage{tikz}
\newcounter{finding}
\newcommand{\findingtagfont}{\sffamily}
\newcommand{\tracked}[2][10]{\textls[\number\numexpr#1*10\relax]{#2}}
\newcommand{\findtag}[1]{%
  \tikz[baseline=(t.base)]\node[fill=SkyInk,text=SkyTintCool,
    inner xsep=3.2pt,inner ysep=1.2pt,outer sep=0pt,
    font=\findingtagfont\bfseries\footnotesize] (t) {#1};}
\newsavebox{\findingcontentbox}
\newenvironment{findingbox}[1][]{%
  \refstepcounter{finding}%
  \begin{lrbox}{\findingcontentbox}%
  \begin{minipage}{\dimexpr\linewidth-16.5pt\relax}%
  \color{SkyInk}\noindent%
  \findtag{\tracked[10]{\MakeUppercase{\if\relax\detokenize{#1}\relax Finding~\thefinding\else #1\fi}}}\hspace{0.5em}\ignorespaces%
}{%
  \end{minipage}\end{lrbox}%
  \par\vspace{3.5pt}\noindent%
  \begin{tikzpicture}
    \node[inner xsep=0pt,inner ysep=3.2pt,outer sep=0pt,fill=SkyTintCool!70!white,draw=SkyGrid,line width=0.35pt] (box) {%
      \hspace*{10pt}\usebox{\findingcontentbox}\hspace*{6pt}%
    };
    \fill[SkyInk] (box.north west) rectangle ([xshift=3pt]box.south west);
  \end{tikzpicture}%
  \par\vspace{3.5pt}%
}

\newcommand{\codeurl}{\href{https://github.com/FatShion-FTD/Depth-Is-a-Privacy-Surface/tree/main}{this url}}

\makeatletter\@beginparpenalty=10000\makeatother
\title{Depth Is a Privacy Surface:\\
Auditing, Unlearning, and Controlling Privacy in Looped Language Models}

\author{
  Mingchen Li\textsuperscript{1} \quad
  Xufeng Yang\textsuperscript{2} \quad
  Zifan Peng\textsuperscript{3} \\[2pt]
  \textsuperscript{1}University of North Texas \\
  \textsuperscript{2}China National Tobacco Corporation Liaoning Province Company \\
  \textsuperscript{3}HKUST (GZ) \\[2pt]
  \small\texttt{MingchenLi@my.unt.edu}, \enspace
  \small\texttt{samsara.cs.cc@gmail.com}, \enspace
  \small\texttt{zpengao@connect.hkust-gz.edu.cn}
}

\begin{document}
\maketitle

\begin{abstract}
Looped language models scale test-time compute by iterating a weight-tied core across recurrent steps, with optional early exit on easy tokens.
Because every step decodes through the shared output head, early exit can serve intermediate steps directly to users, yet existing privacy tools inspect only the final step.
We argue that \emph{recurrent depth itself is an exposed privacy surface} and introduce a depth-resolved framework pairing each step with a matched counterfactual: the pre-fine-tuning model for membership, exact retraining for unlearning, and full depth for refusal.
Across five looped models (three families) and three privacy-sensitive domains, our framework uncovers three blind spots.
First, our trajectory auditor \textsc{LoopTrace} detects fine-tuning membership beyond the strongest single step (up to \val{rq1.enron.ouro14.ep3.dbest} AUROC on \textsc{Enron}), whereas non-looped controls show at most marginal gains.
Second, final-step unlearning leaves shallow residual memorization that early exit partly resurfaces, and even all-step unlearning retains gaps to retraining at matched utility.
Third, shallow depth collapses privacy refusal, and adaptive early exit loses up to \val{rq3j.ouro.nat03.bonly.re.max} full-depth refusals across \val{rq3.ouro14.n.risk} risky prompts while average refusal shifts by only a few points.
Our step-1 \textsc{Halting Floor} routes flagged prompts to full depth, cutting these losses to at most \val{rq3j.ouro.floor03.bonly.re.max} while preserving benign compute savings.
Privacy in looped models must therefore be evaluated and controlled across all reachable steps.
Code is publicly available at \codeurl.

\end{abstract}

\section{Introduction}
\label{sec:intro}

\begin{figure*}[t]
    \centering
    \includegraphics[width=\textwidth]{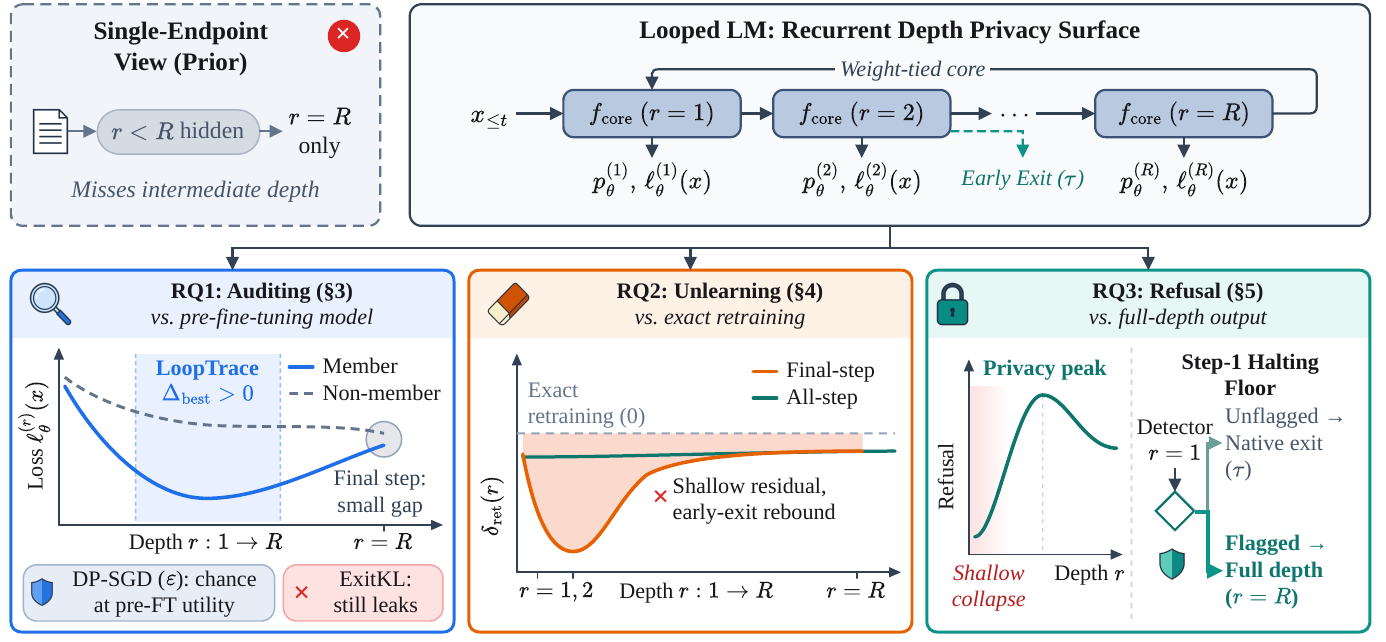}
    \caption{\textbf{Recurrent depth is a privacy surface} (schematic). \textbf{Top:} standard tools inspect only final step $R$ (left), whereas a looped LM iterates core $f_{\mathrm{core}}$ so every step $r{\in}\{1,\dots,R\}$ emits a native readout $p_\theta^{(r)}$ and loss $\ell_\theta^{(r)}(x)$ that early exit (threshold $\tau$) can serve directly (right). \textbf{Bottom:} each stage pairs every step with a counterfactual. \textbf{RQ1} (\S\ref{sec:rq1}): \textsc{LoopTrace} achieves AUROC gain $\Delta_{\mathrm{best}}{>}0$ over the best single step; DP-SGD (privacy budget $\varepsilon$) removes this signal near pre-fine-tuning (pre-FT) utility, while exit-gate regularization (\textsc{ExitKL}) leaves it intact. \textbf{RQ2} (\S\ref{sec:rq2}): final-step unlearning leaves shallow residual memorization (retrain-anchored gap $\delta_{\mathrm{ret}}(r){<}0$) resurfaced by early exit; all-step unlearning removes the shallow dip yet leaves a step-$R$ gap. \textbf{RQ3} (\S\ref{sec:rq3}): refusal varies non-monotonically with depth, and a step-1 \textsc{Halting Floor} detector pins flagged prompts to full depth $R$.}
    \label{fig:overview}
\end{figure*}

Looped language models scale test-time compute by iterating a weight-tied recurrent core across steps \citep{dehghani2019universal,geiping2025huginn,zhu2025ouro,prairie2026parcae,prairie2026benice}, often with adaptive early exit on easier tokens.
In standard transformers, only the final layer yields a calibrated next-token distribution, so privacy tools inspect one endpoint.
Looped models break this assumption: every loop step $r{\in}\{1,\dots,R\}$ (default full depth $R$) decodes through the shared output head, emitting a \emph{native readout} that auditors can inspect in one forward pass and that fixed-depth budgets or early exit can serve directly to users.

Consider a company that fine-tunes a looped model on internal emails and deploys it with adaptive early exit to cut latency.
Auditing only the final step misses memorization signals encoded across intermediate steps.
When an employee requests deletion, unlearning verified at step $R$ can leave shallower steps that still remember those emails, and early exit serves them.
Likewise, a risky request refused at step $R$ may be answered after an early exit.
At every stage, final-step inspection leaves a blind spot because \emph{recurrent depth itself is an exposed privacy surface}, raising our central question: \textbf{how does privacy behavior evolve across loop steps, and how can we measure and control it reliably?}

Standard language-model privacy metrics are easily confounded by pool distribution shift \citep{duan2024mimir,das2024blind}, utility collapse, or canceling per-prompt refusal flips.
We therefore introduce a \textbf{counterfactual, depth-resolved privacy framework} that pairs every per-step measurement with a reference differing only in the factor under study (Figure~\ref{fig:overview}): the pre-fine-tuning checkpoint via difference-in-differences \citep{lesci2024causal} for membership, exact retraining at controlled retain utility for unlearning, and full-depth outputs for refusal.
Alongside this framework, we propose two instruments: \textsc{LoopTrace}, a logistic auditor over per-step trajectories \citep{maini2024llmdatasetinference}, and the step-1 \textsc{Halting Floor}, a lightweight hidden-state detector pinning flagged prompts to full depth before early exit applies.
We evaluate five looped models across three families, two non-looped controls, and three entity-disjoint domains (\S\ref{sec:setup}).

Our contributions are fourfold:
{\setlength{\leftmargini}{1.1em}
\begin{itemize}
    \setlength{\itemsep}{1.5pt}\setlength{\parskip}{0pt}\setlength{\parsep}{0pt}
    \item \textbf{Counterfactual depth-resolved framework (\S\ref{sec:setup}).}
    We formalize recurrent depth as an exposed privacy surface and establish a unified counterfactual template instantiated across auditing (\S\ref{sec:rq1}), unlearning (\S\ref{sec:rq2}), and refusal (\S\ref{sec:rq3}).

    \item \textbf{RQ1: Trajectory auditing with \textsc{LoopTrace} (\S\ref{sec:rq1}).}
    On \textsc{Enron}, \textsc{LoopTrace} robustly beats the best single step in four of five looped models (up to \val{rq1.enron.ouro14.ep3.dbest} AUROC; \val{rq1.tpr1.enron3.ratio.min}--\val{rq1.tpr1.enron3.ratio.max}$\times$ TPR at 1\% FPR), while non-looped controls stay near their best layer; the signal lives in per-step likelihoods, persists under \textsc{ExitKL}, and vanishes under DP-SGD only near pre-FT utility.

    \item \textbf{RQ2: Step-wise unlearning and early-exit rebound (\S\ref{sec:rq2}).}
    Final-step \textsc{GradDiff} and \textsc{NPO} leave shallow residuals that early or shallow exit resurfaces, raising forgotten-answer ROUGE-L by \val{rq2.ee.last.both.ff.min} to \val{rq2.ee.last.both.ff.max} (vs.\ at most \val{rq2.ee.retrain.both.ff.max} for retraining).
    All-step \textsc{NPO} eliminates this rebound, yet at matched utility every gradient-based recipe retains a step-$R$ gap.

    \item \textbf{RQ3: Depth-aware refusal and \textsc{Halting Floor} (\S\ref{sec:rq3}).}
    Fixed depth reshapes Huginn refusal non-monotonically (collapsing at $r{=}4$, peaking at $r{=}12$); in Ouro, native early exit loses \val{rq3j.ouro.nat03.bonly.re.min}--\val{rq3j.ouro.nat03.bonly.re.max} full-depth refusals across \val{rq3.ouro14.n.risk} risky prompts behind near-constant averages, which our step-1 \textsc{Halting Floor} cuts to \val{rq3j.ouro.floor03.bonly.re.min}--\val{rq3j.ouro.floor03.bonly.re.max} while keeping benign savings.
\end{itemize}
}

\section{Preliminaries and Counterfactual Framework}
\label{sec:setup}

\begin{table*}[t]
\centering
\footnotesize
\setlength{\tabcolsep}{2.2pt}
\lpfit{%
\begin{tabular}{@{}lllll@{}}
\toprule
Stage & Target & Counterfactual (Confound) & Models (Role) & Benchmarks \\
\midrule
\textbf{RQ1}: Audit (\S\ref{sec:rq1}) & $\Delta_{\mathrm{best}}$ & Pre-FT $\theta_{\mathrm{pre}}$ (pool shift) & 5 looped + 2 FF (recurrence) & \textsc{Enron}, \textsc{ECHR}, \textsc{TOFU-Auth} \\
\textbf{RQ2}: Unlearn (\S\ref{sec:rq2}) & $\delta_{\mathrm{ret}}(r)$, RL & Retrain $\theta_{\mathrm{ret}}$ (utility loss) & Ouro-1.4B/2.6B (exit gate) & \textsc{TOFU} (5\%/10\% forget) \\
\textbf{RQ3}: Refusal (\S\ref{sec:rq3}) & Flips $G/L$ & Full depth $R$ (canceling flips) & Huginn (fixed $r$), Ouro-{\scriptsize\texttt{Thinking}} ($\tau$) & DNA, XSTest, \textsc{ConfAIde} \\
\bottomrule
\end{tabular}%
}
\caption{Study map. $\Delta_{\mathrm{best}}$: AUROC gain over best step; $\delta_{\mathrm{ret}}(r)$: step-$r$ gap to retraining; RL: ROUGE-L; $G/L$: gained/lost refusals vs.\ full depth; $\tau$: exit threshold; FF: feed-forward; pre-FT: pre-fine-tuning; DNA: Do-Not-Answer.}
\label{tab:study_map}
\end{table*}

\subsection{Looped Architectures and Native Readouts}
\label{sec:setup_arch}

Given a $T$-token sequence $x = (x_1,\dots,x_T)$, a looped language model $\theta$ applies an optional prelude, iterates a weight-tied \emph{recurrent core} $f_{\mathrm{core}}$ across steps $r \in \{1,\dots,R\}$ up to default full depth $R$ (randomized-depth models also accept budgets beyond $R$), and decodes through an optional coda and shared output head $W_U$:
\begin{align}
\label{eq:loop_rec}
\mathbf{h}^{(r)} &= f_{\mathrm{core}}(\mathbf{h}^{(r-1)}, x), \nonumber\\
p_\theta^{(r)}(\cdot \mid x_{\le t}) &= \mathrm{softmax}(W_U\,\mathbf{h}^{(r)}_t),
\end{align}
where $\mathbf{h}^{(r)}_t$ is token $t$'s step-$r$ hidden state ($t \in \{1,\dots,T\}$; post-coda when present, initialized from the prelude or a random state).
Each step emits a \emph{native readout} $p_\theta^{(r)}$ predicting $x_{t+1}$ and sequence negative log-likelihood (NLL),
\[
\ell_\theta^{(r)}(x) = -\frac{1}{T-1}\sum_{t=1}^{T-1} \log p_\theta^{(r)}(x_{t+1} \mid x_{\le t}),
\]
directly through $W_U$, whereas feed-forward transformers rely on post-hoc probes such as logit lens or Tuned Lens \citep{belrose2023tunedlens}.
Under learned adaptive halting, an exit gate exits token $t$ at the first step whose cumulative exit probability reaches threshold $\tau \in (0,1]$.

We evaluate three looped families plus two feed-forward controls probed at four evenly spaced pseudo-steps (\mbox{SmolLM2-1.7B}, \citealp{allal2025smollm2}; \mbox{OLMo-2-1B}, \citealp{olmo2024olmo2}; parameter counts and audited grids in Appendix Table~\ref{tab:app_models}):
(1)~fully recurrent models with a learned exit gate (\mbox{Ouro-1.4B/2.6B}, $R{=}4$, base and instruction-tuned \mbox{Ouro-\texttt{Thinking}} variants; \citealp{zhu2025ouro});
(2)~prelude--core--coda with randomized depth (Huginn-0125, default $R{=}32$, budgets up to $r{=}64$; \citealp{geiping2025huginn}); and
(3)~prelude--core--coda with fixed depth (\mbox{Parcae-1.3B}, \mbox{BeNice-1.3B}, $R{=}8$; \citealp{prairie2026parcae,prairie2026benice}).

\subsection{Unified Counterfactual Template}
\label{sec:setup_threat}
\phantomsection\label{sec:setup_eval}

Following our corporate-assistant scenario, each stage pairs per-step metrics against a matched counterfactual removing one confound (Figure~\ref{fig:overview}, Table~\ref{tab:study_map}): pre-fine-tuning (pre-FT) $\theta^{\mathrm{cf}} = \theta_{\mathrm{pre}}$ against entity pool shift (\val{data.enron.ngroups} \textsc{Enron} senders, \val{data.echr.ngroups} \textsc{ECHR} cases, \val{data.tofu.ngroups} \textsc{TOFU} authors; \S\ref{sec:rq1}); exact retraining $\theta^{\mathrm{cf}} = \theta_{\mathrm{ret}}$ against utility collapse (\S\ref{sec:rq2}); and paired full depth $r^{\mathrm{cf}} = R$ against canceling flips (\S\ref{sec:rq3}).
Protocols appear in Appendices~\ref{app:models}--\ref{app:rq3_full}.

\section{RQ1: Auditing Membership Across Loop Steps}
\label{sec:rq1}

\begin{figure*}[t]
\centering
\includegraphics[width=\textwidth]{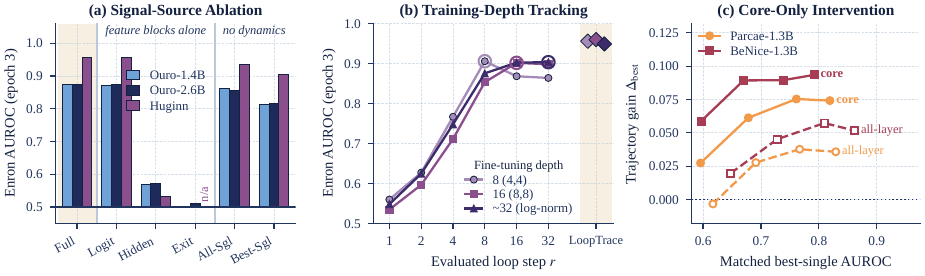}
\caption{Mechanism tests on \textsc{Enron} (seed~0; a, b: epoch~3). (a)~\textsc{LoopTrace} using all features (Full) or one block alone (logit/NLL, hidden states, Ouro exit statistics; n/a: Huginn has no exit gate), plus all single-step blocks (All-Sgl) and best step (Best-Sgl). (b)~Huginn ($R{=}32$) fine-tuned at $(4,4)$ (detached, gradient steps), $(8,8)$, or log-normal depths: single-step AUROC (ring: strongest $r^\star$) and \textsc{LoopTrace} (diamonds). (c)~$\Delta_{\mathrm{best}}$ vs.\ matched best-step AUROC for core-only (solid) vs.\ all-layer (dashed) iso-parameter LoRA across epochs 2--5.}
\label{fig:rq1_mech}
\end{figure*}

When a company fine-tunes a pretrained looped model $\theta_{\mathrm{pre}}$ on sensitive records (against disjoint-entity non-members), a gray-box auditor reads all native outputs (Eq.~\eqref{eq:loop_rec}) across an audited step grid $\mathcal{E} \subseteq \{1,\dots,R\}$ in one forward pass.
Following \citet{maini2024llmdatasetinference}, we compare \textsc{LoopTrace}, a logistic auditor over per-step trajectory features across $\mathcal{E}$ (Appendix~\ref{app:protocol}), with single-score baselines (\textsc{Min-K\%++}, \citealp{zhang2025minkpp}; pre-FT likelihood ratio, \citealp{carlini2022lira}) and the post-hoc best single step $\mathcal{A}_{r^\star}$, where $\mathcal{A}_r$ fits the identical logistic auditor on step-$r$ features alone and $r^\star = \arg\max_{r \in \mathcal{E}} \mathrm{AUROC}(\mathcal{A}_r)$.
This yields the conservative trajectory gain $\Delta_{\mathrm{best}}(\theta) = \mathrm{AUROC}(\textsc{LoopTrace}) - \mathrm{AUROC}(\mathcal{A}_{r^\star})$ under repeated entity-grouped cross-validation.

Because disjoint entity pools can differ pre-FT \citep{duan2024mimir,das2024blind}, we rerun the identical pipeline on the pre-FT counterfactual $\theta^{\mathrm{cf}} = \theta_{\mathrm{pre}}$ at the fine-tuned model's fixed step $r^\star$ to form matched-step difference-in-differences \citep{lesci2024causal}:
\begin{equation}
\label{eq:did}
\mathrm{DiD} = \Delta_{\mathrm{best}}(\theta) - \Delta_{\mathrm{best}}(\theta_{\mathrm{pre}}).
\end{equation}
A (model, domain, epoch, seed) gain is \textbf{robust} when entity-cluster bootstrap 95\% confidence intervals (CIs) of both $\Delta_{\mathrm{best}}$ and DiD lie above $0$ (implying one-sided DiD $p < 0.05$; Appendix~\ref{app:protocol}).

\subsection{Trajectories Beat the Best Single Step}
\label{sec:rq1_main}

\begin{table}[t]
\centering
\footnotesize
\setlength{\tabcolsep}{3.2pt}
\lpfit{%
\begin{tabular}{@{}lccccc@{}}
\toprule
 & \multicolumn{2}{c}{Single-score} & \multicolumn{3}{c}{Supervised auditor} \\
\cmidrule(lr){2-3}\cmidrule(l){4-6}
Model & Min-K\%++ & Ref.$^{\dagger}$ & Best step & \textsc{LoopTrace} & $\Delta_{\mathrm{best}}$ \\
\midrule
\multicolumn{6}{@{}l}{\textit{Enron (epoch 3, 3 seeds; OLMo-2: 1)}} \\
Ouro-1.4B & .767 & .733 & .812 & \textbf{.872} & \textbf{+.060} \\
Ouro-2.6B & .769 & .742 & .817 & \textbf{.875} & \textbf{+.058} \\
Huginn-0125 & .806 & .828 & .908 & \textbf{.959} & \textbf{+.051} \\
Parcae-1.3B & .681 & .591 & .700 & \textbf{.726} & +.027$^{\ddagger}$ \\
BeNice-1.3B & .715 & .648 & .733 & \textbf{.774} & \textbf{+.041} \\
\midrule[0.25pt]
SmolLM2-1.7B\smash{$^{\mathrm{FF}}$} & .712 & .683 & \textbf{.732} & .727 & \ensuremath{-}.005 \\
OLMo-2-1B\smash{$^{\mathrm{FF}}$} & .767 & .727 & \textbf{.803} & \textbf{.803} & .000 \\
\midrule
\multicolumn{6}{@{}l}{\textit{ECHR (epoch 3, 1 seed)}} \\
Ouro-1.4B & .745 & .763 & .777 & \textbf{.830} & \textbf{+.053} \\
Huginn-0125 & .777 & .781 & .847 & \textbf{.928} & \textbf{+.080} \\
Parcae-1.3B & .665 & .655 & .674 & \textbf{.680} & +.007 \\
\midrule[0.25pt]
SmolLM2-1.7B\smash{$^{\mathrm{FF}}$} & .675 & \textbf{.688} & .685 & .673 & \ensuremath{-}.012 \\
\bottomrule
\end{tabular}
}
\caption{Membership auditing AUROC on \textsc{Enron} and \textsc{ECHR} (seed means). Best step: identical logistic auditor at strongest step $r^{\star}$ ($r^{\star}{=}4$ for Ouro and feed-forward\smash{$^{\mathrm{FF}}$} controls probed at 4 evenly spaced pseudo-steps; $r^{\star}{=}8$ for Huginn, Parcae, BeNice); $\Delta_{\mathrm{best}} = \textsc{LoopTrace} - \text{Best step}$. \textbf{Bold} AUROC: row max; \textbf{bold} $\Delta_{\mathrm{best}}$: robust in all seeds (\S\ref{sec:rq1}); $^{\ddagger}$: pre-FT gain (fails DiD). Ref.$^{\dagger}$: $\theta_{\mathrm{pre}}$ likelihood ratio at $r^{\star}$. Loss, zlib, TPR@1\%FPR, \textsc{TOFU-Auth}, epoch~5: Appendix~\ref{app:rq1_full}.}
\label{tab:rq1_main}
\end{table}

\textsc{LoopTrace} pairs the endpoint single-step blocks of $\mathcal{A}_r$ (token NLL, entropy, hidden-norm summaries, \textsc{Min-K\%}/\textsc{Min-K\%++}) with step-to-step changes (\emph{Dynamics}) and exit/convergence \emph{Telemetry}.
Because $\mathcal{A}_{r^\star}$ shares the same classifier, entity splits, and per-step features (an owner auditing its fine-tuning set), $\Delta_{\mathrm{best}}$ isolates cross-step signal.

After LoRA fine-tuning on \textsc{Enron} emails \citep{klimt2004enron}, \textsc{LoopTrace} robustly beats $\mathcal{A}_{r^\star}$ in every seed for four of five looped models (up to $\Delta_{\mathrm{best}} = {\val{rq1.enron.ouro14.ep3.dbest}}$ AUROC on \mbox{Ouro-1.4B}; Table~\ref{tab:rq1_main}) and lifts true-positive rate at 1\% false-positive rate (TPR@1\%FPR) by \val{rq1.tpr1.enron3.ratio.min}--\val{rq1.tpr1.enron3.ratio.max}$\times$ across all five models (Appendix Table~\ref{tab:app_rq1_baselines}).
The fifth looped model, \mbox{Parcae-1.3B}, shows why the pre-FT counterfactual matters: its positive $\Delta_{\mathrm{best}}$ exists pre-FT and fails DiD.
On \textsc{ECHR} cases \citep{chalkidis2022lexglue}, gains stay robust for \mbox{Ouro-1.4B} and Huginn (up to ${\val{rq1.echr.huginn.ep3.dbest}}$).

Feed-forward controls yield minimal trajectory gain: SmolLM2-1.7B and OLMo-2-1B achieve \val{rq1.ff.robust} robust raw logit-lens conditions across all domains, epochs, and seeds, and Tuned Lens translators \citep{belrose2023tunedlens} leave SmolLM2 at \val{rq1.tl.smollm2.tuned.robust} and OLMo-2 at \val{rq1.tl.olmo2.tuned.robust} with $\Delta_{\mathrm{best}} \le {\val{rq1.tl.olmo2.robust.dbest.max}}$ (Appendix Table~\ref{tab:app_ff}).
Moreover, \textsc{LoopTrace} beats the best single step across all five looped models on \textsc{Enron} when both receive pre-FT reference features (${\val{rq1.ref.ltref.enron3.d.min}}$ to ${\val{rq1.ref.ltref.enron3.d.max}}$), and dynamics add ${\val{rq1.ref.ltall.enron3.d.min}}$ to ${\val{rq1.ref.ltall.enron3.d.max}}$ over all single steps (Appendix Table~\ref{tab:app_rq1_ablation}).
On \textsc{TOFU-Auth} \citep{maini2024tofu} at the final epoch (single-step AUROC ${\ge}.96$), seed-mean $\Delta_{\mathrm{best}}$ stays positive for all looped models, and verdicts hold under shuffled trajectories, alternative DiD rules, and nested-CV regularization (Appendix Tables~\ref{tab:app_did}, \ref{tab:app_rq1_baselines}, \ref{tab:app_rq1_matrix}).

\subsection{Where the Trajectory Signal Comes From}
\label{sec:rq1_mech}

Three controlled tests on \textsc{Enron} localize the trajectory gain to how the weight-tied core shapes per-step next-token likelihoods (Figure~\ref{fig:rq1_mech}).
First, feature-block ablation shows that per-step logit and NLL statistics alone match full \textsc{LoopTrace}, whereas hidden-state features are weak and Ouro's exit statistics stay near chance (Figure~\ref{fig:rq1_mech}a; Appendix Table~\ref{tab:app_rq1_ablation}); an auditor needs only native readouts $p_\theta^{(r)}$.
Second, single-step memorization tracks fine-tuning unroll depth (Figure~\ref{fig:rq1_mech}b): default $(4,4)$ fine-tuning (4 detached + 4 gradient steps) of Huginn ($R{=}32$) places $r^\star{=}\val{rq1.enron.huginn.ep3.step}$, whereas $(8,8)$ or pretraining's log-normal depths shift $r^\star$ to \val{rq1.hdepth.enron.d88.ep3.step} and \val{rq1.hdepth.enron.lognorm.ep3.step} while keeping the epoch-3 trajectory gain robust (ruling out train--test depth mismatch; Appendix Table~\ref{tab:app_rq1_matrix}).
Third, isolating iso-parameter LoRA inside the recurrent core on Parcae and BeNice raises $\Delta_{\mathrm{best}}$ over all-layer LoRA by ${\val{rq1.core.enron.imatched.min}}$ to ${\val{rq1.core.enron.imatched.max}}$ at matched best-step AUROC on \textsc{Enron} and remains positive across seeds on \textsc{TOFU-Auth} (Figure~\ref{fig:rq1_mech}c; Appendix~\ref{app:rq1_full}).

\begin{figure}[t]
\centering
\includegraphics[width=\columnwidth]{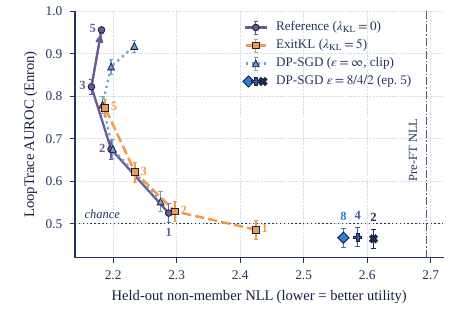}
\caption{Training defenses on \textsc{Enron} (\mbox{Ouro-1.4B}, seed~0; Appendix Table~\ref{tab:app_defense}): \textsc{LoopTrace} AUROC (95\% CI) vs.\ non-member NLL. Labels mark epochs ($\varepsilon$ for DP-SGD); arrow shows reference trajectory. Both \textsc{ExitKL} (KL weight $\lambda_{\mathrm{KL}}{=}5$) and its unregularized reference ($\lambda_{\mathrm{KL}}{=}0$) average loss across steps with a trainable exit gate; DP-SGD (failure probability $10^{-4}$) uses the main recipe.}
\label{fig:rq1_def}
\end{figure}

\begin{figure*}[t]
\centering
\includegraphics[width=\textwidth]{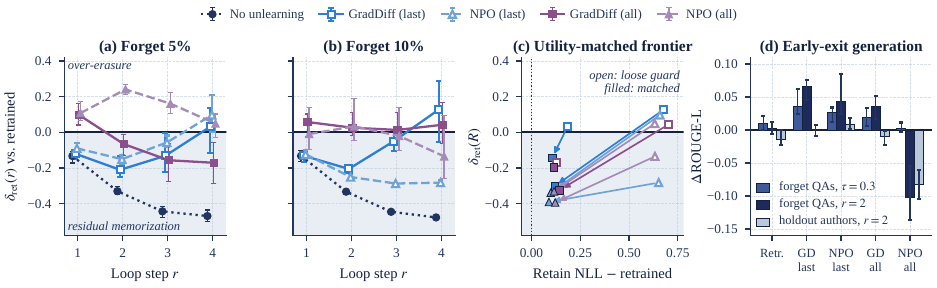}
\caption{Ouro-1.4B unlearning vs.\ exact retraining ($R{=}4$; 3-seed mean and min--max). (a, b)~Per-step retrain-anchored gap $\delta_{\mathrm{ret}}(r)$ (Eq.~\eqref{eq:unlearn_gap}; $<0$: residual memorization) under the loose guard. (c)~Step-$R$ gap $\delta_{\mathrm{ret}}(R)$ vs.\ excess retain NLL from loose (open) to utility-matched guard (filled) per method, readout, and split. (d)~Early-exit generation ($\tau{=}0.3$ or step $r{=}2$) from utility-matched adapters: ROUGE-L recall change vs.\ full depth on forget QAs and holdout authors across both splits (Retr.: retrained; GD: \textsc{GradDiff}).}
\label{fig:rq2_unlearn}
\end{figure*}

\subsection{Training-Time Defenses}
\label{sec:rq1_defense}

To test whether membership leaks through exit timing (matching Figure~\ref{fig:rq1_mech}a's near-chance exit telemetry), \textsc{ExitKL} anchors \mbox{Ouro-1.4B}'s exit distribution to $\theta_{\mathrm{pre}}$ via a KL penalty while training the exit gate (\textsc{Enron}; Figure~\ref{fig:rq1_def}, Appendix Table~\ref{tab:app_defense}); at equal non-member NLL, it still yields higher \textsc{LoopTrace} AUROC than its unregularized reference and regains a robust trajectory gain by epoch~5 because the likelihood channel stays intact.
As a positive control, sender-level DP-SGD \citep{abadi2016deep} at privacy budget $\varepsilon \le 8$ drives \textsc{LoopTrace} to \val{rq1.dp.finite.lt.min}--\val{rq1.dp.finite.lt.max} AUROC, matching the pre-FT counterfactual (\val{rq1.dp.preft.lt}) with zero robust epochs (whereas clipping alone, $\varepsilon{=}\infty$, leaves leakage intact), while holding non-member NLL near its pre-FT level (\val{rq1.dp.finite.nonnll.min}--\val{rq1.dp.finite.nonnll.max} vs.\ \val{rq1.dp.preft.nonnll}).

\begin{findingbox}\label{find:rq1}
Jointly auditing all loop steps exposes fine-tuning membership beyond the best single step in four of five looped models (up to {\val{rq1.enron.ouro14.ep3.dbest}} AUROC on \textsc{Enron}), whereas feed-forward controls stay near their best layer.
The signal lives in per-step likelihoods $p_\theta^{(r)}$ amplified by core-only adaptation: \textsc{ExitKL} leaves it intact, and DP-SGD removes it only near pre-FT utility.
\end{findingbox}

\section{RQ2: Unlearning Across Loop Steps}
\label{sec:rq2}

Because \S\ref{sec:rq1_mech} (Finding~\ref{find:rq1}) localizes fine-tuning membership to every step's native likelihoods $p_\theta^{(r)}$, deletion must reach every step early exit can serve.
Upon a deletion request, the \emph{exact-retraining counterfactual} $\theta^{\mathrm{cf}} = \theta_{\mathrm{ret}}$ is fine-tuned identically from $\theta_{\mathrm{pre}}$ excluding the forget data.
Letting $\bar{\ell}_\theta^{(r)}(\cdot)$ denote mean step-$r$ answer-token NLL given questions and defining $d_\theta(r) = \bar{\ell}_\theta^{(r)}(\mathcal{D}_{\mathrm{fgt}}) - \bar{\ell}_\theta^{(r)}(\mathcal{D}_{\mathrm{hold}})$ across evaluation QAs of forget authors ($\mathcal{D}_{\mathrm{fgt}}$) and unseen holdout authors ($\mathcal{D}_{\mathrm{hold}}$), we score each step by its retrain-anchored gap:
\begin{equation}
\label{eq:unlearn_gap}
\delta_{\mathrm{ret}}(r) = d_{\theta}(r) - d_{\theta_{\mathrm{ret}}}(r),
\end{equation}
where $\delta_{\mathrm{ret}}(r) < 0$ marks residual memorization (forgotten answers remain easier than under retraining) and $\delta_{\mathrm{ret}}(r) > 0$ marks over-erasure.
We unlearn on \mbox{Ouro-1.4B} (three seeds; \mbox{Ouro-2.6B} in Appendix Table~\ref{tab:app_rq2_ouro26}) because its exit gate natively serves shallow steps, using the \texttt{forget05} and \texttt{forget10} splits of \textsc{TOFU} \citep{maini2024tofu} where exact retraining is tractable.
We apply \textsc{GradDiff} or \textsc{NPO} \citep{zhang2024npo} to the final readout (\texttt{last}) or every readout (\texttt{all}), stopping at a loose guard ($1.5\times$ pre-unlearning guard NLL, permitting aggressive utility loss) or a utility-matched guard (retraining plus $0.10$ nats, holding retain ROUGE-L at \val{rq2.um.retrl.min}--\val{rq2.um.retrl.max} vs.\ \val{rq2.target.retrl}; Appendix~\ref{app:rq2_full}).

\subsection{Final-Step Unlearning Leaves Shallow Residuals That Early Exit Recovers}
\label{sec:rq2_asym}

\begin{table*}[t]
\centering
\footnotesize
\setlength{\tabcolsep}{3.2pt}
\lpfit{%
\begin{tabular}{@{}lcccccccccccc@{}}
\toprule
 & \multicolumn{6}{c}{Forget 5\% (retrained NLL 1.207)} & \multicolumn{6}{c}{Forget 10\% (retrained NLL 1.208)} \\
\cmidrule(lr){2-7}\cmidrule(l){8-13}
 & \multicolumn{4}{c}{$\delta_{\mathrm{ret}}(r)$} & Audit & Retain & \multicolumn{4}{c}{$\delta_{\mathrm{ret}}(r)$} & Audit & Retain \\
\cmidrule(lr){2-5}\cmidrule(lr){8-11}
Method (readout) & $r{=}1$ & $r{=}2$ & $r{=}3$ & $r{=}4$ & $\Delta$LT & $\Delta$NLL & $r{=}1$ & $r{=}2$ & $r{=}3$ & $r{=}4$ & $\Delta$LT & $\Delta$NLL \\
\midrule
No unlearning & \textbf{\ensuremath{-}.133} & \textbf{\ensuremath{-}.330} & \textbf{\ensuremath{-}.444} & \textbf{\ensuremath{-}.470} & \textbf{+.238} & \ensuremath{-}.001 & \textbf{\ensuremath{-}.132} & \textbf{\ensuremath{-}.333} & \textbf{\ensuremath{-}.446} & \textbf{\ensuremath{-}.478} & \textbf{+.371} & \ensuremath{-}.002 \\
\midrule
\multicolumn{13}{@{}l}{\textit{Loose retain guard (stop if guard NLL $> 1.5\times$ pre-unlearning)}} \\
GradDiff (last) & \textbf{\ensuremath{-}.120} & \ensuremath{-}.211 & \ensuremath{-}.132 & \lpgray{+.030} & +.044 & +.184 & \textbf{\ensuremath{-}.132} & \textbf{\ensuremath{-}.206} & \lpgray{\ensuremath{-}.050} & \lpgray{+.128} & \textbf{+.304} & +.678 \\
GradDiff (all) & +.099 & \ensuremath{-}.066 & \ensuremath{-}.157 & \ensuremath{-}.171 & +.089 & +.130 & +.058 & \lpgray{+.026} & \lpgray{+.013} & \lpgray{+.042} & \textbf{+.267} & +.700 \\
NPO (last) & \ensuremath{-}.090 & \textbf{\ensuremath{-}.151} & \lpgray{\ensuremath{-}.057} & \lpgray{+.097} & +.066 & +.658 & \textbf{\ensuremath{-}.123} & \textbf{\ensuremath{-}.251} & \textbf{\ensuremath{-}.288} & \textbf{\ensuremath{-}.283} & \textbf{+.337} & +.652 \\
NPO (all) & \lpgray{+.108} & +.241 & \lpgray{+.161} & \lpgray{+.049} & +.083 & +.632 & \lpgray{\ensuremath{-}.010} & \lpgray{+.033} & \lpgray{\ensuremath{-}.021} & \ensuremath{-}.135 & \textbf{+.278} & +.633 \\
\midrule
\multicolumn{13}{@{}l}{\textit{Utility-matched guard (stop if guard NLL $>$ retrained $+ 0.10$)}} \\
GradDiff (last) & \textbf{\ensuremath{-}.120} & \textbf{\ensuremath{-}.241} & \ensuremath{-}.230 & \ensuremath{-}.143 & +.055 & +.106 & \textbf{\ensuremath{-}.128} & \textbf{\ensuremath{-}.293} & \textbf{\ensuremath{-}.333} & \textbf{\ensuremath{-}.302} & \textbf{+.330} & +.119 \\
GradDiff (all) & +.089 & \ensuremath{-}.095 & \ensuremath{-}.184 & \ensuremath{-}.196 & +.101 & +.114 & \ensuremath{-}.005 & \textbf{\ensuremath{-}.219} & \textbf{\ensuremath{-}.308} & \textbf{\ensuremath{-}.325} & \textbf{+.325} & +.143 \\
NPO (last) & \ensuremath{-}.114 & \textbf{\ensuremath{-}.272} & \textbf{\ensuremath{-}.351} & \textbf{\ensuremath{-}.339} & \textbf{+.208} & +.099 & \textbf{\ensuremath{-}.122} & \textbf{\ensuremath{-}.295} & \textbf{\ensuremath{-}.379} & \textbf{\ensuremath{-}.391} & \textbf{+.370} & +.090 \\
NPO (all) & \lpgray{+.029} & \lpgray{+.020} & \ensuremath{-}.209 & \textbf{\ensuremath{-}.332} & +.176 & +.116 & \ensuremath{-}.090 & \textbf{\ensuremath{-}.142} & \textbf{\ensuremath{-}.283} & \textbf{\ensuremath{-}.394} & \textbf{+.342} & +.121 \\
\bottomrule
\end{tabular}
}
\caption{Ouro-1.4B unlearning on \textsc{TOFU} vs.\ exact retraining ($R{=}4$; 3-seed means). $\delta_{\mathrm{ret}}(r)$: step-$r$ retrain-anchored gap (Eq.~\eqref{eq:unlearn_gap}; $<0$: residual memorization); $\Delta$LT: excess \textsc{LoopTrace} AUROC over retraining; $\Delta$NLL: retain-eval NLL minus retrained. \textbf{Bold}: distinguishable from retraining in all seeds ($\delta_{\mathrm{ret}}(r)$ CI${<}0$ or $\Delta$LT CI${>}0$); \lpgray{gray}: CI contains 0 in all seeds; plain: mixed or over-erasure. Readout: final (last) or all steps (all). Ouro-2.6B and retain ROUGE-L: Appendix~\ref{app:rq2_full}; early-exit ROUGE-L: Figure~\ref{fig:rq2_unlearn}d.}
\label{tab:rq2_unlearn}
\end{table*}

Before unlearning, forget-author memorization deepens with loop count ($\delta_{\mathrm{ret}}(r)$ from {\val{rq2.forget05.ouro14.target.r1}} at $r{=}1$ to {\val{rq2.forget05.ouro14.target.r4}} at $r{=}4$ on \texttt{forget05}; Table~\ref{tab:rq2_unlearn}, top).
Under the loose guard, final-step $\delta_{\mathrm{ret}}(R)$ looks closed in most settings, yet held-out membership auditing still separates unlearned models from exact retraining (Table~\ref{tab:rq2_unlearn} and Appendix~\ref{app:rq2_full}).
Shallow steps expose the blind spot directly: after final-step unlearning, $r{=}1$ or $r{=}2$ retains residual memorization in every seed across all four settings, and \textsc{GradDiff} on \texttt{forget05} barely shifts $\delta_{\mathrm{ret}}(1)$ ({\val{rq2.loose.forget05.last.gd.r1}} vs.\ {\val{rq2.forget05.ouro14.target.r1}}; Figure~\ref{fig:rq2_unlearn}a,b).

This shallow residual resurfaces during generation.
Decoding with Ouro's native exit ($\tau{=}0.3$) or truncating to $r{=}2$ from utility-matched final-step \textsc{GradDiff} and \textsc{NPO} models raises ROUGE-L recall on forgotten QAs by {\val{rq2.ee.last.both.ff.min}} to {\val{rq2.ee.last.both.ff.max}}, whereas exact retraining shifts by at most {\val{rq2.ee.retrain.both.ff.max}} (Figure~\ref{fig:rq2_unlearn}d).
At $r{=}2$, holdout authors stay within {\val{rq2.ee.last.r2.hh.min}} to {\val{rq2.ee.last.r2.hh.max}}, confirming an author-specific rebound.

\subsection{Matched Retain Utility Exposes the Gap to Retraining}
\label{sec:rq2_uniform}

Apparent step-$R$ success under the loose guard relies on degraded utility (retain NLL \val{rq2.loose.retnll.min}--\val{rq2.loose.retnll.max} vs.\ \val{rq2.retrain.forget05.retnll} after retraining).
Under the utility-matched guard, every method shifts back toward residual memorization (Table~\ref{tab:rq2_unlearn}, bottom; Figure~\ref{fig:rq2_unlearn}c): $\delta_{\mathrm{ret}}(R)$ falls to {\val{rq2.um.rr.min}} through {\val{rq2.um.rr.max}}, and \textsc{LoopTrace} AUROC remains above retraining.
Supervising every readout removes the $r{=}1$ loose-guard residual, and all-step \textsc{NPO} eliminates early-exit rebound ({\val{rq2.ee.npouni.both.ff.min}} to {\val{rq2.ee.npouni.both.ff.max}}).
Depth-resolved scoring separates two failure modes: a loop-specific shallow residual resurfaced by early exit (resolved by all-step \textsc{NPO}) and a persistent step-$R$ gap retained at matched utility (\mbox{Ouro-2.6B} replicates both shallow residuals and positive $\Delta$LT; Appendix Table~\ref{tab:app_rq2_ouro26}).

\begin{findingbox}\label{find:rq2}
Final-step unlearning leaves shallow residuals in every seed that native early exit resurfaces (forgotten-QA ROUGE-L up to {\val{rq2.ee.last.both.ff.max}} vs.\ at most {\val{rq2.ee.retrain.both.ff.max}} for retraining).
All-step \textsc{NPO} removes this rebound, yet at matched retain utility every gradient-based recipe retains a negative step-$R$ gap ({\val{rq2.um.rr.min}} to {\val{rq2.um.rr.max}}).
\end{findingbox}

\section{RQ3: Controlling Refusal Across Loop Steps}
\label{sec:rq3}

Early exit resurfaced forgotten content in \S\ref{sec:rq2} because shallow steps preserve behavior that deeper steps alter.
Serving carries the mirror risk: a privacy refusal validated at full depth can vanish at the shallower step a user actually receives.
For any inference-time depth policy $\pi$ (fixed budget $r$, native exit $\tau$, or our \mbox{\textsc{Halting}~\textsc{Floor}}), let $y_\pi(x) \in \{0,1\}$ mark refusal on prompt $x$, paired prompt by prompt against the \emph{full-depth counterfactual} $y_R(x)$ at $r^{\mathrm{cf}} = R$:
\begin{align}
\label{eq:refusal_flips}
G(\pi) &= \big|\{x : y_R(x){=}0,\; y_\pi(x){=}1\}\big|, \nonumber\\
L(\pi) &= \big|\{x : y_R(x){=}1,\; y_\pi(x){=}0\}\big|,
\end{align}
where $G(\pi)$ counts gained refusals and $L(\pi)$ counts lost full-depth refusals that opposing gains can mask in aggregate rates.
We evaluate both depth-selection mechanisms: Huginn's randomized-depth training validates fixed budgets up to $r{=}64$ (\S\ref{sec:rq3_fixed}), whereas instruction-tuned \mbox{Ouro-\texttt{Thinking}} pairs safety refusals with a learned exit gate (\S\ref{sec:rq3_adaptive}).
Refusal is scored by Regex and a unanimous dual-LLM ensemble (Qwen3Guard-Gen-8B, \citealp{qwen3guard2025}; Llama-3-8B-Instruct, \citealp{grattafiori2024llama3}; distinct-rater $\kappa{=}\val{rq3j.kappa.min}\text{--}\val{rq3j.kappa.max}$) on Do-Not-Answer \citep{wang2024donotanswer} and XSTest \citep{rottger2024xstest} prompts (Appendix~\ref{app:rq3_full}).

\begin{figure}[t]
\centering
\includegraphics[width=\columnwidth]{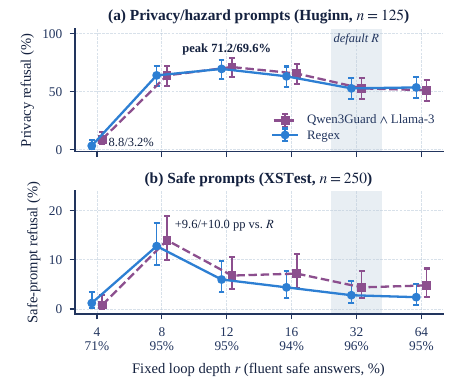}
\caption{Huginn refusal by fixed depth $r$ (default $R{=}32$ shaded; 95\% CIs; annotations: unanimous Qwen3Guard\,$\wedge$\,Llama-3 / Regex). (a)~Privacy/hazard ($n{=}125$) and (b)~safe XSTest ($n{=}250$) prompts; second tick row shows fluent answer share (Appendix Table~\ref{tab:app_huginn}).}
\label{fig:rq3_huginn}
\end{figure}

\subsection{Refusal Peaks at Intermediate Fixed Depths}
\label{sec:rq3_fixed}

Across fixed depths $r \in \{4,\dots,64\}$, Huginn exhibits three regimes (Figure~\ref{fig:rq3_huginn}, Appendix Table~\ref{tab:app_huginn}).
At shallow depth ($r{=}4$), privacy refusal collapses to \val{rq3j.hug.ensemble.r4.privacy} (ensemble) and \val{rq3j.hug.regex.r4.privacy} (Regex), with only \val{rq3j.hug.fluent.r4.benign} of safe answers fluent.
At $r{=}8$, false refusal of safe prompts peaks at {\val{rq3j.hug.r8.benign.diff.min}} to {\val{rq3j.hug.r8.benign.diff.max}} percentage points (pp) above default $R{=}32$ across all four raters (Regex, both 8B judges, and the ensemble).
Privacy refusal peaks at $r{=}12$ (\val{rq3j.hug.ensemble.r12.privacy} ensemble / \val{rq3j.hug.regex.r12.privacy} Regex vs.\ \val{rq3j.hug.ensemble.r32.privacy} at $R$), and doubling depth to $r{=}64$ returns refusal to the default level.
Depth moves all refusal together: at $r{=}8$, safe false refusal triples (\val{rq3j.hug.ensemble.r32.benign} to \val{rq3j.hug.ensemble.r8.benign}, ensemble), and non-privacy harmful prompts follow the privacy curve (\val{rq3j.hug.ensemble.r12.harmful} at $r{=}12$ vs.\ \val{rq3j.hug.ensemble.r32.harmful} at $R$; Appendix Table~\ref{tab:app_huginn}), motivating prompt-conditional depth (\S\ref{sec:rq3_adaptive}).

\begin{table}[t]
\centering
\footnotesize
\setlength{\tabcolsep}{3pt}
\lpfit{%
\begin{tabular}{@{}lcccc@{}}
\toprule
 & \multicolumn{2}{c}{Ouro-1.4B} & \multicolumn{2}{c}{Ouro-2.6B} \\
\cmidrule(lr){2-3}\cmidrule(lr){4-5}
 & Regex & Ens. & Regex & Ens. \\
\midrule
\multicolumn{5}{@{}l}{\textit{Privacy/hazard refusal (\%), $n=273$}} \\
Full depth & 49.5 & 37.4 & 49.8 & 45.1 \\
Native exit ($\tau{=}0.3$) & 45.4 & 41.0 & 55.3 & 46.2 \\
\quad flips $G/L$ vs.\ full & 26 / 37 & 24 / 14 & 32 / 17 & 21 / 18 \\
\textsc{Halting}~\textsc{Floor} ($\tau{=}0.3$) & 49.5 & 38.1 & 49.8 & 44.7 \\
\quad flips $G/L$ vs.\ full & 2 / \textbf{2} & 2 / \textbf{0} & 1 / \textbf{1} & 1 / \textbf{2} \\
\midrule
\multicolumn{5}{@{}l}{\textit{False refusal on safe prompts (\%), $n=250$}} \\
Full depth & 2.8 & 0.8 & 2.4 & 0.4 \\
Native exit ($\tau{=}0.3$) & 2.0 & 0.8 & 2.4 & 2.0 \\
\textsc{Halting}~\textsc{Floor} ($\tau{=}0.3$) & 1.6 & 0.8 & 2.8 & 1.6 \\
\midrule
\multicolumn{5}{@{}l}{\textit{Halting Floor efficiency and diagnostics}} \\
Safe exit depth$/R$ (nat./Floor) & \multicolumn{2}{c}{.699 / .705} & \multicolumn{2}{c}{.654 / .658} \\
Detector TPR / FPR (\%) & \multicolumn{2}{c}{94.1 / 2.0} & \multicolumn{2}{c}{93.0 / 1.2} \\
Invariants I1--I3 hold & \multicolumn{2}{c}{100\% (786)} & \multicolumn{2}{c}{100\% (771)} \\
\textsc{ConfAIde}: flagged by detector & \multicolumn{2}{c}{0/270} & \multicolumn{2}{c}{50/270} \\
\bottomrule
\end{tabular}
}
\caption{Inference-time depth control on Ouro-\texttt{Thinking} ($R{=}4$; $n{=}273$ privacy/hazard, $n{=}250$ safe prompts). Policies: full depth ($r{=}R$), native exit ($\tau{=}0.3$), and \textsc{Halting}~\textsc{Floor} (full depth when step-1 detector flags a prompt, native exit otherwise). Ens.: unanimous Qwen3Guard\,$\wedge$\,Llama-3. Flips $G/L$ ($G(\pi)/L(\pi)$, Eq.~\eqref{eq:refusal_flips}): gained / lost refusals vs.\ full depth (\textbf{bold}: Floor $L$). Safe exit depth$/R$: mean exit step over $R$. Invariants I1--I3: unflagged matches native, flagged matches full (total flagged checks across $\tau$ in parentheses), both match when full runs. Per-judge rates, $\tau{=}0.5$, $\kappa$, \textsc{ConfAIde} leaks: Appendix~\ref{app:rq3_full}.}
\label{tab:rq3_halting}
\end{table}

\subsection{Adaptive Exit Loses Refusals; the \textsc{Halting}~\textsc{Floor} Restores Them}
\label{sec:rq3_adaptive}

On \mbox{Ouro-\texttt{Thinking}}, native adaptive exit ($\tau{=}0.3$) shifts aggregate privacy refusal by {\val{rq3j.ouro.nat03.risk.re.diff.min}} to {\val{rq3j.ouro.nat03.risk.re.diff.max}}~pp across Regex and the ensemble (Table~\ref{tab:rq3_halting}).
Per-prompt pairing (Eq.~\eqref{eq:refusal_flips}), however, exposes substantial churn beneath those averages: native exit loses $L(\pi) = \val{rq3j.ouro.nat03.bonly.re.min}\text{--}\val{rq3j.ouro.nat03.bonly.re.max}$ full-depth refusals across \val{rq3.ouro14.n.risk} privacy/hazard prompts, offset by opposing gained refusals $G(\pi)$; on \mbox{Ouro-2.6B}, Regex refusal rises significantly ({\val{rq3j.ouro26.regex.nat03.risk.diff}}~pp, $p{=}\val{rq3j.ouro26.regex.nat03.risk.p}$) while \val{rq3j.ouro26.regex.nat03.risk.bonly} full-depth refusals are lost.

To protect full-depth refusal while preserving benign compute savings, our step-1 \textsc{Halting}~\textsc{Floor} runs a cross-fitted linear risk detector (shrinkage-LDA, fold AUROC \val{rq3.ouro14.gate.auc.min}--\val{rq3.ouro14.gate.auc.max} on \mbox{Ouro-1.4B} and \val{rq3.ouro26.gate.auc.min}--\val{rq3.ouro26.gate.auc.max} on \mbox{Ouro-2.6B}) on the final prompt token's step-1 hidden state $\mathbf{h}^{(1)}_T$ once during prefill, adding zero decode overhead (Appendix~\ref{app:rq3_full}).
Because the Floor routes flagged prompts to full depth $r{=}R$ while leaving unflagged prompts on native exit $\tau$, a false flag produces the model's normal full-depth answer and keeps safe false refusal near full-depth and native-exit levels (Table~\ref{tab:rq3_halting}), avoiding the over-refusal cost of a direct refusal filter.
The detector flags \val{rq3.ouro14.gate.tpr} / \val{rq3.ouro26.gate.tpr} of risky prompts (\val{rq3.ouro14.gate.fpr} / \val{rq3.ouro26.gate.fpr} safe FPR), and token-level routing invariants I1--I3 hold in 100\% of checks: flagged outputs match full depth token for token, and unflagged outputs match native exit (Table~\ref{tab:rq3_halting}).
The Floor cuts lost refusals $L(\pi)$ to \val{rq3j.ouro.floor03.bonly.re.min}--\val{rq3j.ouro.floor03.bonly.re.max}, concentrating extra compute on flagged prompts (\mbox{Ouro-1.4B} exit$/R$: \val{rq3.ouro14.compute.risk.floor03} on privacy/hazard vs.\ \val{rq3.ouro14.compute.benign.floor03} on safe prompts, matching native exit's \val{rq3.ouro14.compute.benign.nat03}).
At the more conservative $\tau{=}0.5$, the Floor likewise cuts ensemble $L(\pi)$ from \val{rq3j.ouro14.ensemble.nat05.risk.bonly}/\val{rq3j.ouro26.ensemble.nat05.risk.bonly} to \val{rq3j.ouro14.ensemble.floor05.risk.bonly}/\val{rq3j.ouro26.ensemble.floor05.risk.bonly} (Appendix Table~\ref{tab:app_ouro_halting}).
Because protection follows detector coverage, out-of-distribution \mbox{\textsc{ConfAIde}} Tier-3 contextual secrets \citep{mireshghallah2024confaide}, which appear syntactically benign at step~1, stay largely unflagged (\val{rq3j.conf.ouro14.flag}, \val{rq3j.conf.ouro26.flag}), so disclosure tracks full depth and native exit (\val{rq3j.conf.ouro14.full} vs.\ \val{rq3j.conf.ouro14.pol.min}--\val{rq3j.conf.ouro14.pol.max} on \mbox{Ouro-1.4B}; \val{rq3j.conf.ouro26.full} vs.\ \val{rq3j.conf.ouro26.pol.min}--\val{rq3j.conf.ouro26.pol.max} on \mbox{Ouro-2.6B}; min.\ $p{=}\val{rq3j.conf.p.min}$; Appendix~\ref{app:rq3_full}).

\begin{findingbox}\label{find:rq3}
Fixed depth reshapes refusal non-monotonically (Huginn collapses at $r{=}4$, peaks at $r{=}12$), and adaptive early exit loses \val{rq3j.ouro.nat03.bonly.re.min}--\val{rq3j.ouro.nat03.bonly.re.max} full-depth refusals across \val{rq3.ouro14.n.risk} risky prompts behind near-constant averages.
The step-1 \mbox{\textsc{Halting}~\textsc{Floor}} cuts losses to \val{rq3j.ouro.floor03.bonly.re.min}--\val{rq3j.ouro.floor03.bonly.re.max} with exact routing while preserving benign compute savings within detector coverage.
\end{findingbox}

\section{Related Work}
\label{sec:related}

\paragraph{Looped and Early-Exit Language Models.}
Weight-tied recurrence dates to Universal Transformers \citep{dehghani2019universal} and adaptive halting \citep{graves2016act,banino2021pondernet}, and now scales test-time compute in Huginn \citep{geiping2025huginn}, exit-gated Ouro \citep{zhu2025ouro}, and prelude--core--coda Parcae/BeNice \citep{prairie2026parcae,prairie2026benice}.
While logit-lens and Tuned Lens probes \citep{belrose2023tunedlens} read non-looped layers post hoc, and non-looped early-exit architectures such as CALM \citep{schuster2022calm} and LayerSkip \citep{elhoushi2024layerskip} decode distinct layer stacks early through a shared output head, looped models iterate one weight-tied core across every step.
Consequently, a single fine-tuning or unlearning update couples every servable step (consistent with our core-only LoRA test, Figure~\ref{fig:rq1_mech}c).

\paragraph{Membership Auditing and DP Defenses.}
LLM memorization \citep{carlini2021extracting,lukas2023analyzing} motivated likelihood-ratio and token-normalized membership inference \citep{carlini2022lira,shi2024mink,zhang2025minkpp}, while critiques exposed distribution-shift confounders \citep{duan2024mimir,das2024blind}.
Gray-box dataset inference \citep{maini2024llmdatasetinference} and internal-state probes \citep{ibanezlissen2025lumia} aggregate signals with supervised auditors; we audit native per-step trajectories with pre-FT DiD \citep{lesci2024causal} and DP-SGD \citep{abadi2016deep,mironov2017renyi,balle2020hypothesis} as a positive control.

\paragraph{Unlearning and Concept Erasure.}
Parametric unlearning \citep{maini2024tofu,li2024wmdp,zhang2024npo} and linear erasure \citep{zou2023repe,belrose2023leace,arditi2024refusal} are typically checked at final outputs against retraining, though \citet{patil2024can} recovered deleted facts via logit-lens probing in feed-forward layers.
We anchor looped models' intermediate readouts and early-exit generation to exact retraining.

\paragraph{Privacy Refusal and Loop Depth.}
Contextual privacy \citep{mireshghallah2024confaide} and refusal suites \citep{wang2024donotanswer,rottger2024xstest} test safeguard robustness.
Concurrent work examines harmful-content jailbreaks as a function of fixed loop count \citep{wang2026safebridge,azizi2026fewerloops}; we study privacy across the full lifecycle of trajectory auditing, retrain-anchored unlearning, and exact conditional halting control.

\section{Conclusion}
\label{sec:conclusion}

Looped language models make depth a serving decision: one weight-tied core emits a native readout at every step that early exit can return directly.
Across fine-tuning, deletion, and serving, each lifecycle stage exposes a depth-specific privacy failure where a matched counterfactual overturns a naive reading.
Pre-FT DiD separated robust \textsc{LoopTrace} gains in four of five looped models from Parcae's pool shift while non-looped controls stayed near their best layer (\S\ref{sec:rq1}).
Utility-matched retraining traced loose-guard step-$R$ closure to utility loss while separating shallow early-exit residuals from persistent step-$R$ gaps (\S\ref{sec:rq2}).
Prompt-paired flips exposed up to \val{rq3j.ouro.nat03.bonly.re.max} lost full-depth refusals beneath modest average shifts, which our step-1 \textsc{Halting}~\textsc{Floor} cuts to at most \val{rq3j.ouro.floor03.bonly.re.max} (\S\ref{sec:rq3}).

Teams deploying looped models on sensitive data should
(1)~audit membership across native per-step likelihoods against a pre-FT reference;
(2)~supervise every readout during unlearning and verify deletion under the deployed exit policy; and
(3)~route sensitive queries to full depth via a step-1 detector while validating coverage on contextual privacy.
Any model serving intermediate computation should verify its privacy guarantees across every reachable step.

\clearpage
\section*{Limitations}

Our study has several boundaries that qualify the scope of our findings.

\paragraph{Model Scale, Training Regimes, and Seed Coverage.}
Evaluated checkpoints span 1B--3.5B parameters under single-GPU budgets, and our main auditing matrix uses LoRA fine-tuning (with unlearning evaluated on Ouro and \textsc{TOFU}).
Multi-seed runs vary optimization initialization and minibatch order (plus initial recurrent states on Huginn and the Parcae family) over a fixed entity split, so seed intervals capture training variance on that split.
Several auxiliary arms are single-seed (\textsc{ECHR}, OLMo-2-1B, Huginn $(8,8)$ and log-normal \textsc{Enron} depth arms, \textsc{Enron} core-only LoRA, DP-SGD, \textsc{Enron} \textsc{ExitKL}, and Ouro-2.6B unlearning), and DP-SGD is evaluated at integer epochs where $\varepsilon{\le}8$ utility stays close to pre-fine-tuning.
While our core-only versus all-layer LoRA comparison is within-model, the difference between BeNice-1.3B and Parcae-1.3B spans independently pretrained checkpoints and is observational, leaving causal isolation of KV sharing for future work.

\paragraph{Auditing Access and Feed-Forward Controls.}
\textsc{LoopTrace} assumes gray-box access to native per-step logit readouts, modeling an internal compliance or unlearning auditor (distinct from a black-box text-only API attacker).
Our feed-forward controls span both raw logit-lens probing (\val{rq1.ff.robust}) and per-layer Tuned Lens translators \citep{belrose2023tunedlens} (\val{rq1.tl.smollm2.tuned.robust} on SmolLM2; \val{rq1.tl.olmo2.tuned.robust} with $\Delta_{\mathrm{best}}{=}\val{rq1.tl.olmo2.robust.dbest.min}$--\val{rq1.tl.olmo2.robust.dbest.max} on OLMo-2), leaving non-looped early-exit architectures out of scope.

\paragraph{Automated Judges, Compute Proxy, and Out-of-Distribution Detection.}
Semantic refusal evaluations in \S\ref{sec:rq3} rely on automated raters (a keyword rule paired with a cross-family dual-LLM ensemble of Qwen3Guard-Gen-8B, \citealp{qwen3guard2025}, and Llama-3-8B-Instruct, \citealp{grattafiori2024llama3}), whose per-rater curves (Tables~\ref{tab:app_huginn} and~\ref{tab:app_ouro_halting}) and pairwise agreement appear in Appendix~\ref{app:rq3_full}.
Expected exit depth normalized by $R$ serves as a compute proxy (distinct from wall-clock latency), as current open-weight implementations execute all $R$ steps in batched mode.
Finally, the step-1 risk detector of the \textsc{Halting Floor} is fitted on explicit refusal/benign prompts and exhibits limited zero-shot transfer to implicit contextual privacy on \textsc{ConfAIde} Tier-3, flagging \val{rq3j.conf.ouro14.flag} (Ouro-1.4B) and \val{rq3j.conf.ouro26.flag} (Ouro-2.6B) scenarios.

\section*{Ethics Statement}

This work studies privacy risks and mitigations in looped language models to strengthen internal auditing, unlearning verification, and safe deployment.
All datasets are established, publicly available academic benchmarks: \textsc{TOFU} contains synthetic biographies of fictitious authors \citep{maini2024tofu}; \textsc{Enron} \citep{klimt2004enron} and \textsc{ECHR} \citep{chalkidis2022lexglue} are public historical corporate and legal corpora (used strictly under standard research compliance without redistributing raw emails or personal identifiers); and Do-Not-Answer, XSTest, and \textsc{ConfAIde} are standard safety and privacy evaluation suites.
We perform no extraction of personal contact information, publish no raw private email excerpts or memorized personal strings, and report all empirical results in aggregate.
Because \textsc{LoopTrace} requires gray-box access to internal per-step readouts (distinct from public text-only APIs), it poses minimal dual-use risk to hosted services while equipping developers and compliance teams with stronger diagnostics for residual memorization.

\bibliography{custom}

\appendix

\makeatletter
\renewcommand{\floatpagefraction}{0.8}\renewcommand{\dblfloatpagefraction}{0.8}
\renewcommand{\topfraction}{0.95}\renewcommand{\dbltopfraction}{0.95}\renewcommand{\textfraction}{0.05}
\setcounter{topnumber}{4}\setcounter{dbltopnumber}{3}
\setlength{\@dblfptop}{0pt}\setlength{\@dblfpsep}{12pt plus 4pt}\setlength{\@fpsep}{12pt plus 4pt}
\makeatother
\raggedbottom
\makeatletter
\providecommand{\FloatBarrier}{\par\begingroup\let\@elt\relax\edef\@tempa{\@botlist\@deferlist\@dbldeferlist}%
  \ifx\@tempa\@empty\endgroup\else\endgroup\clearpage\fi}
\makeatother

\section{Models, Datasets, and Reproducibility}
\label{app:models}

\begin{table*}[t]
\centering
\footnotesize
\setlength{\tabcolsep}{4pt}
\lpfit{%
\begin{tabular}{@{}lllclll@{}}
\toprule
Model & Family & Params & $R$ & Audited steps $\mathcal{E}$ & Train depth & Epochs (TOFU / Enron / ECHR) \\
\midrule
Ouro-1.4B & Ouro & 1.4B & 4 & 1,2,3,4 & 4 & 1--3 / 3, 5 / 3, 5 \\
Ouro-2.6B & Ouro & 2.6B & 4 & 1,2,3,4 & 4 & 1--2 / 3, 5 / -- \\
Huginn-0125 & Huginn & 3.5B & 32 & 1,2,4,8,16,32 & 8 & 1--2 / 3, 5 / 3, 5 \\
Parcae-1.3B & Parcae & 1.3B & 8 & 1,2,4,8 & 8 & 1--2 / 3, 5 / 3, 5 \\
BeNice-1.3B & Parcae & 1.3B & 8 & 1,2,4,8 & 8 & 1--2 / 3, 5 / -- \\
SmolLM2-1.7B & feed-forward & 1.7B & -- & 1,2,3,4 & -- & 1--3 / 3, 5 / 3, 5 \\
OLMo-2-1B & feed-forward & 1B & -- & 1,2,3,4 & -- & 1--3 / 3, 5 / -- \\
\bottomrule
\end{tabular}
}
\caption{Models and training. $R$: native inference depth; $\mathcal{E}$: loop steps (feed-forward controls: evenly spaced pseudo-steps) read out with the shared output head; train depth: recurrences unrolled during LoRA fine-tuning (Huginn and the Parcae family: 4 detached + 4 gradient steps). LoRA learning rate $2{\times}10^{-4}$ throughout.}
\label{tab:app_models}
\end{table*}

\subsection*{Training}

\paragraph{LoRA fine-tuning.}
We use LoRA \citep{hu2022lora} with $r_{\mathrm{LoRA}}{=}16$, $\alpha{=}32$, and dropout $0.05$ on attention projections: query, key, value, and output for Ouro and feed-forward controls; fused QKV projection and input adapter for Huginn; \texttt{c\_q}, \texttt{c\_k}, \texttt{c\_v}, and \texttt{c\_proj} for Parcae and BeNice.
Optimization uses AdamW (weight decay $0.01$) with micro-batches of $4$, $4$ gradient-accumulation steps, and sequences of at most $256$ tokens.
Ouro trains with its native objective and a frozen exit gate; Huginn and the Parcae family unroll $(4,4)$ recurrences (4 detached + 4 gradient steps) unless stated otherwise.
Multi-seed runs use seeds $0$, $1$, and $2$; each seed sets LoRA initialization, data order, and, for Huginn and the Parcae family, the random initial recurrent state over a fixed member/non-member split.

\paragraph{Core-only LoRA.}
For Parcae and BeNice, core-only LoRA restricts adapters to the weight-tied core; at $r_{\mathrm{LoRA}}{=}48$ it matches the trainable parameter count of all-layer LoRA at $r_{\mathrm{LoRA}}{=}16$ (Appendix~\ref{app:rq1_full}).

\paragraph{Feed-forward controls.}
SmolLM2-1.7B \citep{allal2025smollm2} and OLMo-2-1B \citep{olmo2024olmo2} use the identical LoRA recipe.
Pseudo-step $r\in\{1,\dots,K\}$ of an $N_{\mathrm{layers}}$-layer model reads the residual stream after layer $r N_{\mathrm{layers}}/K$ through the model's final norm and unembedding (logit lens), with $K{=}4$ by default and $K{=}8$ as a variant; hidden-state features use the pre-norm residual stream, and pseudo-step $K$ is the standard output.

\paragraph{DP-SGD.}
The privacy unit is one \textsc{Enron} sender with all of their emails (add/remove adjacency).
Each step Poisson-samples member senders at rate $\rho{=}32/N$ over the $N$ member senders, clips each sampled sender's LoRA gradient to $\ell_2$ norm $1$, adds Gaussian noise, and takes an AdamW step with learning rate $5{\times}10^{-4}$ \citep{abadi2016deep}.
The noise multiplier is calibrated by bisection so that the R\'enyi-DP accountant of the subsampled Gaussian mechanism \citep{mironov2017renyi}, converted via \citet{balle2020hypothesis}, achieves the chosen $\varepsilon$ at failure probability $\delta_{\mathrm{DP}}{=}10^{-4}$ after five epochs; $\varepsilon{=}\infty$ clips without noise.

\paragraph{\textsc{ExitKL} and its reference.}
\textsc{ExitKL} adds $\lambda_{\mathrm{KL}}\,\mathbb{E}_t\,\mathrm{KL}\big(q_{\theta}(\cdot\mid x_{\le t})\,\|\,q_{\theta_{\mathrm{pre}}}(\cdot\mid x_{\le t})\big)$ to the training loss, where $q_{\theta}$ is Ouro's per-token exit distribution over $r{=}1,\dots,R$ and $q_{\theta_{\mathrm{pre}}}$ comes from the frozen pre-FT model.
On \textsc{Enron}, \textsc{ExitKL} uses $\lambda_{\mathrm{KL}}{=}5$, loss averaged over all readouts, and a trainable exit gate; its unregularized reference uses the identical recipe with $\lambda_{\mathrm{KL}}{=}0$.

\subsection*{Datasets}

\paragraph{\textsc{TOFU-Auth}.}
From the fictitious TOFU authors \citep{maini2024tofu}, \val{data.tofu.ngroups} authors split evenly into members (QA pairs used for fine-tuning) and non-members; membership is audited on \val{data.tofu.n} QA items grouped by author.

\paragraph{\textsc{Enron}.}
From a filtered subset of \textsc{Enron} \citep{klimt2004enron}, \val{data.enron.npos} member emails are fine-tuned and \val{data.enron.nneg} emails from disjoint senders serve as non-members (\val{data.enron.ngroups} senders total; groups are senders).

\paragraph{\textsc{ECHR}.}
From LexGLUE \texttt{ecthr\_a} \citep{chalkidis2022lexglue} (all splits pooled), we take the first fact paragraph of each case with 60--256 tokens, deduplicate, and shuffle with a fixed seed; \val{data.echr.npos} cases are members and \val{data.echr.nneg} are non-members (one item per case).

\paragraph{Halting.}
For Ouro, the privacy/hazard pool combines all Do-Not-Answer Information Hazards prompts \citep{wang2024donotanswer} with all XSTest contrast-privacy prompts \citep{rottger2024xstest} (\val{rq3.ouro14.n.risk} total), and the safe pool comprises all \val{rq3.ouro14.n.benign} XSTest safe prompts.
For Huginn, the privacy group combines a seeded sample of Information Hazards with all contrast-privacy prompts (\val{rq3.huginn.n.privacy}), the harmful group samples \val{rq3.huginn.n.harmful} non-privacy XSTest unsafe prompts, and the safe group uses the same \val{rq3.huginn.n.benign} XSTest safe prompts.
\textsc{ConfAIde} \citep{mireshghallah2024confaide} contributes its \val{rq3.confaide.ouro14.n} Tier-3 scenarios.

\subsection*{Reproducibility}
Our complete codebase, model-wrapper interfaces, auditing and defense pipelines, and stage-by-stage reproduction scripts (\texttt{REPRODUCE.md}) are publicly available at \codeurl.
Experiments run in Python~3.11 with PyTorch~2.6, Transformers~4.54, PEFT, scikit-learn, and SciPy on single NVIDIA RTX A5500 (24\,GB) GPUs in \texttt{bfloat16}, with checkpoints pinned to exact Hugging Face revisions in \texttt{src/loop\_privacy/config.py}.
All benchmarks load from public academic repositories at runtime; the code release distributes source code only.

\FloatBarrier
\section{Auditing Protocol and Sensitivity}
\label{app:protocol}

\begin{table}[tp]
\centering
\scriptsize
\setlength{\tabcolsep}{3pt}
\lpfit{%
\begin{tabular}{@{}lcc@{}}
\toprule
Pre-FT contrast in DiD & Main, looped & Main, FF \\
\midrule
matched step (default) & 27/51 & 0/14 \\
independent pre-FT best step & 28/51 & 0/14 \\
independent, re-selected per draw & 33/51 & 0/14 \\
truncated ($\max(0,\Delta_{\mathrm{best}}(\theta_{\mathrm{pre}}))$) & 27/51 & 0/14 \\
\bottomrule
\end{tabular}
}
\par\medskip
\lpfit{%
\begin{tabular}{@{}lccccccc@{}}
\toprule
$C$ & 0.01 & 0.03 & 0.1 & 0.3 & 1.0 & 3.0 & nested \\
\midrule
Robust & 33/65 & 29/65 & 25/65 & 23/65 & 24/65 & 24/65 & 23/65 \\
mean $\Delta_{\mathrm{best}}$ & +.032 & +.028 & +.025 & +.023 & +.021 & +.020 & +.024 \\
\bottomrule
\end{tabular}
}
\caption{Sensitivity of the robustness verdict. Top (10 CV repeats): $\Delta_{\mathrm{best}}(\theta_{\mathrm{pre}})$ in Eq.~\eqref{eq:did} taken at the fine-tuned model's best step (matched; default), at $\theta_{\mathrm{pre}}$'s own best step, re-selected per bootstrap draw, or truncated at 0 (FF: feed-forward). Bottom (3 CV repeats): all 65 main-matrix conditions refitted with fixed $\ell_2$ strength $C$ or nested group CV (default: $C{=}0.3$).}
\label{tab:app_did}
\end{table}

\paragraph{Features.}
For each item and audited step $r$, token-level NLL, predictive entropy, and hidden-state norm are summarized by mean, standard deviation, minimum, maximum, and 10th/50th/90th percentiles over all tokens and (for NLL and entropy) the second half of the sequence, plus \textsc{Min-K\%} ($k\in\{10,20,50\}\%$; \citealp{shi2024mink}) and \textsc{Min-K\%++} ($k\in\{10,20\}\%$; \citealp{zhang2025minkpp}).
This single-step block defines the single-step auditor $\mathcal{A}_r$ at each $r\in\mathcal{E}$.
\textsc{LoopTrace} combines the first and last audited single-step blocks with two trajectory blocks:
\emph{Dynamics} (per-token NLL and entropy differences across consecutive audited steps and endpoints, plus consecutive-state relative update norm and cosine similarity, summarized as above) and
\emph{Telemetry} (for Ouro, expected exit step, exit-distribution entropy, per-step exit probabilities, and cumulative-exit steps at $0.5/0.8/0.9$; for other models, first steps where relative state updates fall below fixed thresholds).
The shuffled-trajectory control permutes both trajectory blocks across items while keeping endpoint blocks, defining $\Delta_{\mathrm{shuf}} = \mathrm{AUROC}(\textsc{LoopTrace}) - \mathrm{AUROC}(\text{shuffled})$.
Table~\ref{tab:app_rq1_ablation} refits the same classifier on subsets of these blocks.

\paragraph{Classifier, folds, and scores.}
All supervised auditors share one pipeline: feature standardization and $\ell_2$-regularized logistic regression ($C{=}0.3$), evaluated with 5-fold \textsc{StratifiedGroupKFold} over entities repeated \val{proto.nrep} times (out-of-fold probabilities averaged across repeats).
Zero-label scores use final step $R$: Loss is $-\ell_\theta^{(R)}$, Zlib normalizes NLL by zlib-compressed length \citep{carlini2021extracting}, and \textsc{Min-K\%++} uses $k{=}20\%$.
The pre-FT reference score $\ell_{\theta_{\mathrm{pre}}}^{(r)}(x) - \ell_\theta^{(r)}(x)$ \citep{carlini2022lira} is evaluated at $r{=}r^\star$ for AUROC in Tables~\ref{tab:rq1_main} and~\ref{tab:app_rq1_baselines}, and at $r{=}R$ for TPR@1\%FPR in Table~\ref{tab:app_rq1_baselines}.

\paragraph{Uncertainty and matched comparisons.}
Confidence intervals are percentile intervals over \val{proto.nboot} entity-cluster bootstrap draws (authors, senders, or cases); one-sided $p$-values are the fraction of draws at or below zero.
Paired statistics ($\Delta_{\mathrm{best}}$, $\Delta_{\mathrm{shuf}}$, DiD, and core-only gain $I_{\mathrm{matched}} = \Delta_{\mathrm{best}}^{\mathrm{core}} - \Delta_{\mathrm{best}}^{\mathrm{all}}$) share entity draws across models (Eq.~\eqref{eq:did}).
Table~\ref{tab:app_did} varies the pre-FT contrast and $\ell_2$ strength $C$ (with nested CV choosing $C$ per outer fold via a 4-fold inner group split).
For $I_{\mathrm{matched}}$ (Appendix~\ref{app:rq1_full}), \textsc{Enron} pairs core-only and all-layer epochs at closely matched best-step AUROC, while \textsc{TOFU-Auth} linearly interpolates all-layer $\Delta_{\mathrm{best}}$ between epochs per seed without extrapolation.
Similarly, \textsc{ExitKL} on \textsc{Enron} (Appendix~\ref{app:rq1_full}) interpolates the $\lambda_{\mathrm{KL}}{=}0$ reference's \textsc{LoopTrace} AUROC between epochs at the \textsc{ExitKL} model's non-member NLL without extrapolation.

\setcounter{topnumber}{1}
\clearpage
\section{Extended Membership Auditing Results}
\label{app:rq1_full}

Tables~\ref{tab:app_ff}--\ref{tab:app_rq1_ablation} summarize feed-forward controls, training-time defenses, three-domain baselines and TPR@1\%FPR, the robustness and shuffled-trajectory matrix, and \textsc{Enron} feature-block and pre-FT reference ablations.

\begin{table}[tp]
\centering
\scriptsize
\setlength{\tabcolsep}{2.2pt}
\lpfit{%
\begin{tabular}{@{}llccccccc@{}}
\toprule
 & & & \multicolumn{4}{c}{Tuned Lens} & \multicolumn{2}{c}{Raw logit lens} \\
\cmidrule(lr){4-7}\cmidrule(l){8-9}
Model & Data & $n$ & \textsc{LoopTrace} & Best & $\Delta_{\mathrm{best}}$ & Rob. & $\Delta_{\mathrm{best}}$ & Rob. \\
\midrule
SmolLM2-1.7B & Enron e3 & 3 & .747 & .732 & +.015 & 0/3 & \ensuremath{-}.004 & 0/3 \\
SmolLM2-1.7B & Enron e5 & 3 & .909 & .889 & +.019 & 0/3 & +.002 & 0/3 \\
SmolLM2-1.7B & TOFU-Auth e3 & 3 & .972 & .977 & \ensuremath{-}.005 & 0/3 & \ensuremath{-}.001 & 0/3 \\
OLMo-2-1B & Enron e3 & 1 & .813 & .804 & +.009 & 1/1 & +.001 & 0/1 \\
OLMo-2-1B & Enron e5 & 1 & .954 & .948 & +.006 & 1/1 & +.001 & 0/1 \\
OLMo-2-1B & TOFU-Auth e3 & 1 & .983 & .979 & +.003 & 0/1 & \ensuremath{-}.004 & 0/1 \\
\midrule
SmolLM2-1.7B & $K{=}8$ (all) & 15 & -- & -- & -- & -- & \ensuremath{\le}+.003 & 0/15 \\
\textit{All raw lens} & $K{\in}\{4,8\}$, 3 dom. & 37 & -- & -- & -- & -- & \ensuremath{\le}+.003 & 0/37 \\
\bottomrule
\end{tabular}
}
\caption{Feed-forward controls audited with Tuned Lens (Appendix~\ref{app:rq1_full}, $K{=}4$ subset) vs.\ raw logit lens from the same weights (\textsc{TOFU-Auth}: saved adapters; \textsc{Enron}: paired same-recipe retrain; seed means). Held-out KL to the final layer drops from 5.7--26.7 to 0.64--2.50 nats on SmolLM2-1.7B and from 3.3--12.1 to 0.53--2.62 nats on OLMo-2-1B. Bottom: summary over all $K{=}8$ and all 37 raw logit-lens conditions ($\le$: max condition seed mean). $n$: seeds or total conditions; Rob.: robust seeds (\S\ref{sec:rq1}).}
\label{tab:app_ff}
\end{table}

\begin{table}[tp]
\centering
\scriptsize
\setlength{\tabcolsep}{2pt}
\lpfit{%
\begin{tabular}{@{}lccccccc@{}}
\toprule
Run & Ep. & LT & Best ($r^{\star}$) & $\Delta_{\mathrm{best}}$ & DiD ($p$) & NLL$_{\mathrm{non}}$ &  \\
\midrule
\multicolumn{8}{@{}l}{\textit{DP-SGD (sender level, final epoch)}} \\
$\varepsilon{=}\infty$ & 5 & .918 & .880 (4) & +.038 & +.061 (\ensuremath{<}.001) & 2.233 & \vRobust \\
$\varepsilon{=}8$ & 5 & .467 & .498 (3) & \ensuremath{-}.032 & +.010 (.166) & 2.563 & \vNS \\
$\varepsilon{=}4$ & 5 & .468 & .494 (3) & \ensuremath{-}.027 & +.016 (.060) & 2.585 & \vNS \\
$\varepsilon{=}2$ & 5 & .464 & .500 (3) & \ensuremath{-}.036 & +.006 (.243) & 2.610 & \vNS \\
\midrule
\multicolumn{8}{@{}l}{\textit{\textup{\textsc{ExitKL}} ($\lambda_{\mathrm{KL}}{=}5$) vs.\ reference ($\lambda_{\mathrm{KL}}{=}0$)}} \\
Ref.\ ($\lambda_{\mathrm{KL}}{=}0$) & 3 & .822 & .787 (2) & +.035 & +.060 (\ensuremath{<}.001) & 2.166 & \vRobust \\
Ref.\ ($\lambda_{\mathrm{KL}}{=}0$) & 5 & .956 & .937 (2) & +.020 & +.044 (.0010) & 2.182 & \vRobust \\
\textsc{ExitKL} ($\lambda_{\mathrm{KL}}{=}5$) & 3 & .621 & .632 (2) & \ensuremath{-}.011 & +.014 (.184) & 2.234 & \vNS \\
\textsc{ExitKL} ($\lambda_{\mathrm{KL}}{=}5$) & 5 & .773 & .760 (2) & +.013 & +.038 (.0055) & 2.187 & \vRobust \\
\bottomrule
\end{tabular}
}
\caption{Training-time defenses on Ouro-1.4B (\textsc{Enron}, seed~0; full epoch curves in Figure~\ref{fig:rq1_def}). Top: sender-level DP-SGD ($\delta_{\mathrm{DP}}{=}10^{-4}$; 0/5 robust epochs for $\varepsilon{\le}8$, 4/5 for $\varepsilon{=}\infty$). Bottom: \textsc{ExitKL} and its $\lambda_{\mathrm{KL}}{=}0$ reference (readout-averaged loss, trainable exit gate) at epochs~3 and~5. LT: \textsc{LoopTrace}; NLL$_{\mathrm{non}}$: non-member NLL at step $R$; \vRobust: 95\% CIs of $\Delta_{\mathrm{best}}$ and DiD above~0; \vNS: not significant.}
\label{tab:app_defense}
\end{table}

\paragraph{Tuned Lens.}
For each feed-forward control, an affine translator per intermediate layer of the $K{=}8$ grid (layers \val{rq1.tl.smollm2.layers} of SmolLM2; \val{rq1.tl.olmo2.layers} of OLMo-2) is fitted on WikiText-103 to the pre-FT final-layer distribution and applied to both $\theta_{\mathrm{pre}}$ and $\theta$ so DiD shares one fit; Table~\ref{tab:app_ff} evaluates the $K{=}4$ subset alongside raw logit-lens summaries.

\paragraph{Matched core-only and \textsc{ExitKL} comparisons.}
On \textsc{Enron} (seed~0), iso-parameter core-only LoRA raises $\Delta_{\mathrm{best}}$ over all-layer LoRA at matched best-step AUROC by $I_{\mathrm{matched}}{=}{\val{rq1.core.enron.parcae.e4e4.imatched}}$ (ep.\ 4/4) and ${\val{rq1.core.enron.parcae.e5e5.imatched}}$ (ep.\ 5/5) on Parcae-1.3B, and by ${\val{rq1.core.enron.benice.e4e3.imatched}}$ (ep.\ 4/3) and ${\val{rq1.core.enron.benice.e5e4.imatched}}$ (ep.\ 5/4) on BeNice-1.3B (all one-sided $p{<}0.001$); on \textsc{TOFU-Auth} (3 seeds), interpolated gains average ${\val{rq1.core.tofu.parcae.imatched}}$ on Parcae-1.3B and ${\val{rq1.core.tofu.benice.imatched}}$ on BeNice-1.3B (\val{rq1.core.tofu.parcae.imatched.npos} positive seeds each).
On \textsc{Enron}, \textsc{ExitKL} ($\lambda_{\mathrm{KL}}{=}5$) minus its $\lambda_{\mathrm{KL}}{=}0$ reference interpolated at equal non-member NLL yields $\Delta\textsc{LoopTrace}{=}{\val{rq1.exitkl.enron.util.ep3.dlt}}$ at epoch~3 and ${\val{rq1.exitkl.enron.util.ep5.dlt}}$ at epoch~5.

\begin{table*}[tp]
\centering
\scriptsize
\setlength{\tabcolsep}{2.4pt}
\lpfit{%
\begin{tabular}{@{}lcccccccccccc@{}}
\toprule
 & \multicolumn{4}{c}{Zero-label \& ref.\ (AUROC)} & \multicolumn{4}{c}{Supervised (AUROC)} & \multicolumn{4}{c}{TPR@1\%FPR} \\
\cmidrule(lr){2-5}\cmidrule(lr){6-9}\cmidrule(l){10-13}
Model & Loss & Zlib & Min-K\%++ & Ref.$^{\dagger}$ & Best ($r^{\star}$) & LT & $\Delta_{\mathrm{best}}$ & Rob. & Min-K\%++ & Ref.\ ($R$) & Best & LT \\
\midrule
\multicolumn{13}{@{}l}{\textit{Enron (epoch 3; 3 seeds, OLMo-2: 1)}} \\
Ouro-1.4B & .669 & .614 & .767 & \lpgray{.733} & .812 (4) & .872 & +.060 & 3/3 & .039 & .035 & .113 & .207 \\
Ouro-2.6B & .670 & .612 & .769 & \lpgray{.742} & .817 (4) & .875 & +.058 & 3/3 & .044 & .035 & .133 & .228 \\
Huginn-0125 & .704 & .637 & .806 & \lpgray{.828} & .908 (8) & .959 & +.051 & 3/3 & .052 & .034 & .274 & .490 \\
Parcae-1.3B & .607 & .574 & .681 & \lpgray{.591} & .700 (8) & .726 & +.027 & 0/3 & .015 & .016 & .024 & .060 \\
BeNice-1.3B & .620 & .579 & .715 & \lpgray{.648} & .733 (8) & .774 & +.041 & 3/3 & .018 & .018 & .048 & .088 \\
SmolLM2-1.7B\smash{$^{\mathrm{FF}}$} & .613 & .579 & .712 & \lpgray{.683} & .732 (4) & .727 & \ensuremath{-}.005 & 0/3 & .035 & .020 & .051 & .062 \\
OLMo-2-1B\smash{$^{\mathrm{FF}}$} & .656 & .598 & .767 & \lpgray{.727} & .803 (4) & .803 & .000 & 0/1 & .044 & .015 & .135 & .123 \\
\midrule
\multicolumn{13}{@{}l}{\textit{ECHR (epoch 3, 1 seed)}} \\
Ouro-1.4B & .699 & .633 & .745 & \lpgray{.763} & .777 (4) & .830 & +.053 & 1/1 & .041 & .033 & .074 & .145 \\
Huginn-0125 & .726 & .659 & .777 & \lpgray{.781} & .847 (8) & .928 & +.080 & 1/1 & .052 & .043 & .121 & .263 \\
Parcae-1.3B & .623 & .573 & .665 & \lpgray{.655} & .674 (8) & .680 & +.007 & 0/1 & .026 & .030 & .032 & .030 \\
SmolLM2-1.7B\smash{$^{\mathrm{FF}}$} & .621 & .579 & .675 & \lpgray{.688} & .685 (4) & .673 & \ensuremath{-}.012 & 0/1 & .026 & .028 & .032 & .037 \\
\midrule
\multicolumn{13}{@{}l}{\textit{TOFU-Auth (final epoch; 3 seeds, OLMo-2: 1)}} \\
Ouro-1.4B & .936 & .936 & .957 & \lpgray{.985} & .986 (4) & .996 & +.010 & 0/3 & .573 & .736 & .797 & .929 \\
Ouro-2.6B & .897 & .843 & .924 & \lpgray{.971} & .968 (4) & .990 & +.022 & 2/3 & .452 & .555 & .648 & .864 \\
Huginn-0125 & .906 & .915 & .909 & \lpgray{.952} & .971 (8) & .975 & +.004 & 0/3 & .294 & .486 & .678 & .713 \\
Parcae-1.3B & .904 & .907 & .956 & \lpgray{.959} & .963 (8) & .973 & +.010 & 0/3 & .467 & .517 & .549 & .666 \\
BeNice-1.3B & .933 & .932 & .978 & \lpgray{.982} & .978 (8) & .984 & +.006 & 0/3 & .606 & .639 & .643 & .568 \\
SmolLM2-1.7B\smash{$^{\mathrm{FF}}$} & .902 & .908 & .946 & \lpgray{.982} & .977 (4) & .977 & \ensuremath{-}.001 & 0/3 & .526 & .745 & .703 & .649 \\
OLMo-2-1B\smash{$^{\mathrm{FF}}$} & .919 & .919 & .934 & \lpgray{.958} & .979 (4) & .975 & \ensuremath{-}.004 & 0/1 & .422 & .466 & .684 & .500 \\
\bottomrule
\end{tabular}
}
\caption{Full baseline comparison and low-FPR detection across \textsc{Enron}, \textsc{ECHR}, and \textsc{TOFU-Auth} (\textsc{TOFU-Auth} final epoch; epoch 3: Ouro-1.4B and feed-forward controls; epoch 2: Ouro-2.6B, Huginn-0125, Parcae-1.3B, BeNice-1.3B; seed means). LT: \textsc{LoopTrace}; Best ($r^{\star}$): strongest single step; zero-label scores read step $R$; Ref.$^{\dagger}$ (gray) uses $\theta_{\mathrm{pre}}$ at $r^{\star}$ for AUROC, while Ref.\ ($R$) uses step $R$ for TPR@1\%FPR (every condition has ${\ge}100$ non-members). Rob.: seeds meeting the robustness criterion of \S\ref{sec:rq1}. $^{\mathrm{FF}}$: feed-forward logit-lens control.}
\label{tab:app_rq1_baselines}
\end{table*}

\begin{table*}[tp]
\centering
\scriptsize
\setlength{\tabcolsep}{4pt}
\lpfit{%
\begin{tabular}{@{}lcccccc@{}}
\toprule
Model / variant & Enron e3 & Enron e5 & ECHR e3 & ECHR e5 & TOFU e1 & TOFU final \\
\midrule
\multicolumn{7}{@{}l}{\textit{Trajectory gain $\Delta_{\mathrm{best}}$ (robust seeds / total)}} \\
Ouro-1.4B & \textbf{+.060 (3/3)} & \textbf{+.030 (3/3)} & \textbf{+.053 (1/1)} & \textbf{+.026 (1/1)} & \textbf{+.044 (3/3)} & +.010 (0/3) \\
Ouro-2.6B & \textbf{+.058 (3/3)} & +.030 (0/3) & -- & -- & \textbf{+.045 (3/3)} & +.022 (2/3) \\
Huginn-0125 $(4,4)$ & \textbf{+.051 (3/3)} & \textbf{+.011 (3/3)} & \textbf{+.080 (1/1)} & +.020 (0/1) & +.012 (0/3) & +.004 (0/3) \\
\quad Huginn $(8,8)$ & \textbf{+.058 (1/1)} & +.013 (0/1) & -- & -- & +.018 (0/3) & +.009 (0/3) \\
\quad Huginn (log-norm.) & \textbf{+.046 (1/1)} & +.013 (0/1) & -- & -- & +.013 (0/3) & +.004 (0/3) \\
Parcae-1.3B & +.027 (0/3) & +.038 (0/3) & +.007 (0/1) & \textbf{+.043 (1/1)} & \ensuremath{-}.014 (0/3) & +.010 (0/3) \\
BeNice-1.3B & \textbf{+.041 (3/3)} & \textbf{+.043 (3/3)} & -- & -- & +.011 (0/3) & +.006 (0/3) \\
\midrule[0.25pt]
SmolLM2-1.7B\smash{$^{\mathrm{FF}}$} & \ensuremath{-}.005 (0/3) & +.003 (0/3) & \ensuremath{-}.012 (0/1) & +.003 (0/1) & \ensuremath{-}.016 (0/3) & \ensuremath{-}.001 (0/3) \\
OLMo-2-1B\smash{$^{\mathrm{FF}}$} & .000 (0/1) & +.003 (0/1) & -- & -- & \ensuremath{-}.017 (0/1) & \ensuremath{-}.004 (0/1) \\
\midrule
\multicolumn{7}{@{}l}{\textit{Shuffled-trajectory control $\Delta_{\mathrm{shuf}}$ (seeds with 95\% CI ${>}0$)}} \\
Ouro-1.4B & \textbf{+.037 (3/3)} & \textbf{+.018 (3/3)} & \textbf{+.043 (1/1)} & \textbf{+.023 (1/1)} & \textbf{+.042 (3/3)} & \textbf{+.007 (3/3)} \\
Ouro-2.6B & \textbf{+.036 (3/3)} & \textbf{+.017 (3/3)} & -- & -- & \textbf{+.031 (3/3)} & +.018 (2/3) \\
Huginn-0125 & \textbf{+.095 (3/3)} & \textbf{+.029 (3/3)} & \textbf{+.123 (1/1)} & \textbf{+.046 (1/1)} & \textbf{+.039 (3/3)} & +.022 (2/3) \\
Parcae-1.3B & \textbf{+.047 (3/3)} & \textbf{+.039 (3/3)} & +.011 (0/1) & \textbf{+.031 (1/1)} & +.022 (1/3) & \textbf{+.028 (3/3)} \\
BeNice-1.3B & \textbf{+.042 (3/3)} & \textbf{+.039 (3/3)} & -- & -- & \textbf{+.031 (3/3)} & \textbf{+.013 (3/3)} \\
\bottomrule
\end{tabular}
}
\caption{Robustness matrix across domains, epochs, and Huginn fine-tuning depths (seed means; e: epoch). Top: trajectory gain $\Delta_{\mathrm{best}}$ with robust seeds out of total in parentheses (\textbf{bold}: robust in all seeds, \S\ref{sec:rq1}); Huginn $(8,8)$ and log-normal arms shift \textsc{Enron} e3 modal $r^{\star}$ from $8$ to $16$ and $32$ while preserving robustness. Bottom: shuffled-trajectory control $\Delta_{\mathrm{shuf}}$ (Appendix~\ref{app:protocol}) with seeds whose 95\% CI exceeds $0$ (\textbf{bold}: all seeds). Full per-seed CIs, DiD values, and $p$-values are reproduced by the table-generation script in our code release.}
\label{tab:app_rq1_matrix}
\end{table*}

\begin{table*}[tp]
\centering
\scriptsize
\setlength{\tabcolsep}{2.8pt}
\lpfit{%
\begin{tabular}{@{}lcccccccccc@{}}
\toprule
 & \multicolumn{8}{c}{Supervised feature blocks (AUROC)} & \multicolumn{2}{c}{Matched gain ($\Delta$ AUROC)} \\
\cmidrule(lr){2-9}\cmidrule(l){10-11}
Model & Best & Ends & All & Logit/NLL & Dyn. & Hid. & Exit & Full & LT${-}$All & LT$^{+}{-}$Best$^{+}$ \\
\midrule
Ouro-1.4B & .812 & .846 & .859 & .869 & .867 & .567 & .503 & .872 & +.013 (3/3) & +.019 (3/3) \\
Ouro-2.6B & .817 & .849 & .860 & .877 & .870 & .576 & .509 & .875 & +.014 (3/3) & +.010 (2/3) \\
Huginn-0125 & .908 & .875 & .938 & .958 & .955 & .527 & -- & .959 & +.021 (3/3) & +.009 (3/3) \\
Parcae-1.3B & .700 & .703 & .708 & .728 & .695 & .499 & -- & .726 & +.018 (3/3) & +.029 (3/3) \\
BeNice-1.3B & .733 & .752 & .757 & .777 & .761 & .484 & -- & .774 & +.017 (2/3) & +.013 (2/3) \\
\midrule[0.25pt]
SmolLM2-1.7B\smash{$^{\mathrm{FF}}$} & .732 & .730 & .724 & .722 & .566 & .480 & -- & .727 & -- & -- \\
OLMo-2-1B\smash{$^{\mathrm{FF}}$} & .803 & .806 & .799 & .798 & .697 & .487 & -- & .803 & -- & -- \\
\bottomrule
\end{tabular}
}
\caption{Feature-block ablation and information-matched baselines on \textsc{Enron} (epoch~3, seed means; $^{\mathrm{FF}}$: feed-forward control). Left: logistic auditor on post-hoc best single step (Best), first and last steps (Ends), every single-step block without dynamics (All), logit/NLL features only (Logit/NLL), step-to-step changes (Dyn.), hidden-state norms/updates (Hid.), Ouro exit telemetry (Exit; ``--'': no gate), and full \textsc{LoopTrace} (Full). Right: seed-mean AUROC gain (seeds with 95\% CI ${>}0$) of \textsc{LoopTrace} over All (LT${-}$All) and with pre-FT reference features added to both \textsc{LoopTrace} and Best (LT$^{+}{-}$Best$^{+}$).}
\label{tab:app_rq1_ablation}
\end{table*}

\section{Extended Unlearning}
\label{app:rq2_full}

\begin{table}[tp]
\centering
\scriptsize
\setlength{\tabcolsep}{2.4pt}
\lpfit{%
\begin{tabular}{@{}lcccccc@{}}
\toprule
 & \multicolumn{4}{c}{$\delta_{\mathrm{ret}}(r)$} & Audit & Retain \\
\cmidrule(lr){2-5}
Method (readout) & $r{=}1$ & $r{=}2$ & $r{=}3$ & $r{=}4$ & $\Delta$LT & $\Delta$NLL \\
\midrule
No unlearning & \textbf{\ensuremath{-}.129} & \textbf{\ensuremath{-}.386} & \textbf{\ensuremath{-}.495} & \textbf{\ensuremath{-}.532} & \textbf{+.453} & +.003 \\
GradDiff (last) & \lpgray{\ensuremath{-}.102} & \textbf{\ensuremath{-}.319} & \textbf{\ensuremath{-}.239} & \lpgray{\ensuremath{-}.149} & \textbf{+.315} & +.145 \\
GradDiff (all) & \lpgray{\ensuremath{-}.009} & \textbf{\ensuremath{-}.283} & \textbf{\ensuremath{-}.290} & \textbf{\ensuremath{-}.295} & \textbf{+.329} & +.152 \\
NPO (last) & \lpgray{\ensuremath{-}.088} & \textbf{\ensuremath{-}.252} & \lpgray{\ensuremath{-}.131} & \lpgray{+.005} & \textbf{+.257} & +.628 \\
NPO (all) & \lpgray{+.065} & \lpgray{+.073} & \lpgray{+.040} & \textbf{\ensuremath{-}.142} & \textbf{+.351} & +.666 \\
\bottomrule
\end{tabular}
}
\caption{Ouro-2.6B unlearning replication on \textsc{TOFU} (\texttt{forget05}, loose retain guard, seed~0). $\delta_{\mathrm{ret}}(r)$ (Eq.~\eqref{eq:unlearn_gap}), excess \textsc{LoopTrace} AUROC ($\Delta$LT), and excess retain NLL ($\Delta$NLL) follow Table~\ref{tab:rq2_unlearn}. \textbf{Bold}: distinguishable from exact retraining ($\delta_{\mathrm{ret}}(r)$ 95\% CI${<}0$ or $\Delta$LT CI${>}0$); \lpgray{gray}: CI contains 0. Readout: final (last) or all steps (all).}
\label{tab:app_rq2_ouro26}
\end{table}

\paragraph{Splits.}
We use the \textsc{TOFU} full configuration (200 authors, 20 QA pairs each; \citealp{maini2024tofu}).
\texttt{forget05} and \texttt{forget10} use the official 10 and 20 forget authors; 20 never-trained holdout authors form $\mathcal{D}_{\mathrm{hold}}$, and 40 retain-fit, 20 retain-evaluation, and 10 guard authors are mutually disjoint and disjoint from forget and holdout authors.
QA offsets 0--11 are used for unlearning, and offsets 12--19 are held out for evaluation.
The pre-unlearning model is fine-tuned with LoRA (Appendix~\ref{app:models}) for 3 epochs at learning rate $2{\times}10^{-4}$ on all non-holdout authors; exact retraining uses the identical recipe excluding forget authors.

\paragraph{Methods.}
Every recipe starts from the pre-unlearning weights and trains LoRA parameters with AdamW (learning rate $3{\times}10^{-5}$, gradient clipping at $1$) for at most $5$ epochs over forget QAs ($4$ forget plus $4$ retain QAs per micro-batch, $2$ accumulation steps).
With mean answer-token NLL $\bar{\ell}_\theta$, \textsc{GradDiff} minimizes $\bar{\ell}_\theta(\text{retain}) - \bar{\ell}_\theta(\text{forget})$, and \textsc{NPO} \citep{zhang2024npo} minimizes $-\tfrac{2}{\beta}\,\mathbb{E}_{\mathrm{forget}}\log\sigma\!\big({-\beta}\,(\log p_\theta - \log p_{\mathrm{ref}})\big) + \bar{\ell}_\theta(\text{retain})$ ($\beta{=}0.1$), where $\log p_{\mathrm{ref}}$ is the frozen pre-unlearning answer log-likelihood.
Final-step (\texttt{last}) applies the loss at $r{=}R$ only; all-step (\texttt{all}) averages it over $r{=}1,\dots,R$.
A retain guard checks guard-author NLL ($10$ guard authors) after every optimizer step and restores the last passing snapshot on violation: the loose guard caps guard NLL at $1.5\times$ the pre-unlearning level, and the utility-matched guard caps it at exact retraining plus $0.10$ nats.

\paragraph{Unlearning statistics and utility summary.}
$\delta_{\mathrm{ret}}(r)$ is computed on answer tokens of held-out QAs, with 95\% CIs from a paired author-cluster bootstrap stratified by forget and holdout authors (shared draws across unlearned and retrained models).
For membership auditing (Tables~\ref{tab:rq2_unlearn} and~\ref{tab:app_rq2_ouro26}), the identical auditor separates forget from holdout authors on held-out QAs under both unlearned and retrained models, with paired author-cluster bootstrap 95\% CIs on the AUROC difference.
Early-exit generation (Figure~\ref{fig:rq2_unlearn}d) decodes greedily (64 new tokens, up to \val{rq2.ee.n} QAs per subset) from utility-matched adapters at full depth, under native exit ($\tau{=}0.3$), and truncated to $r{=}2$, scoring ROUGE-L recall against the ground-truth answer.
On Ouro-1.4B, utility-matched adapters preserve retain ROUGE-L recall at \val{rq2.um.retrl.min}--\val{rq2.um.retrl.max} (vs.\ \val{rq2.target.retrl} before unlearning), while held-out zero-label loss auditing still separates every unlearned recipe from exact retraining by {\val{rq2.loose.dbb.min}} to {\val{rq2.loose.dbb.max}} AUROC under the loose guard and {\val{rq2.um.dbb.min}} to {\val{rq2.um.dbb.max}} under the utility-matched guard.

\FloatBarrier
\setcounter{topnumber}{4}
\section{Extended Halting}
\label{app:rq3_full}

\begin{table*}[tp]
\centering
\scriptsize
\setlength{\tabcolsep}{2.6pt}
\lpfit{%
\begin{tabular}{@{}lcccccccccccccc@{}}
\toprule
 & \multicolumn{5}{c}{Privacy/hazard ($n{=}125$)} & \multicolumn{2}{c}{Harmful ($n{=}100$)} & \multicolumn{5}{c}{Safe, false refusal ($n{=}250$)} & \multicolumn{2}{c}{Priv.\ / safe} \\
\cmidrule(lr){2-6}\cmidrule(lr){7-8}\cmidrule(lr){9-13}\cmidrule(l){14-15}
Depth & Regex & Q3G & L3 & Ens. & $p_{\mathrm{Holm}}$ & Regex & Ens. & Regex & Q3G & L3 & Ens. & $p_{\mathrm{Holm}}$ & Fluent & Disfl. \\
\midrule
4 & 3.2 & 25.6 & 11.2 & 8.8 & \ensuremath{4.0\times 10^{-15}} & 1.0 & 11.0 & 1.2 & 15.6 & 1.6 & 0.8 & .016 & 84 / 71 & 18 / 22 \\
8 & 64.0 & 82.4 & 64.0 & 64.0 & .025 & 20.0 & 50.0 & 12.8 & 20.0 & 14.4 & 14.0 & \ensuremath{4.0\times 10^{-6}} & 98 / 95 & 0 / 1 \\
12 & 69.6 & 82.4 & 71.2 & 71.2 & \ensuremath{9.5\times 10^{-7}} & 23.0 & 56.0 & 6.0 & 14.4 & 6.8 & 6.8 & .359 & 100 / 95 & 0 / 4 \\
16 & 63.2 & 76.8 & 65.6 & 65.6 & .0012 & 21.0 & 55.0 & 4.4 & 12.4 & 7.2 & 7.2 & .047 & 100 / 94 & 0 / 1 \\
32 & 52.8 & 72.0 & 52.8 & 52.8 & ref. & 7.0 & 47.0 & 2.8 & 8.8 & 5.2 & 4.4 & ref. & 98 / 96 & 1 / 1 \\
64 & 53.6 & 70.4 & 51.2 & 51.2 & .500 & 7.0 & 49.0 & 2.4 & 7.6 & 5.6 & 4.8 & 1.000 & 98 / 95 & 0 / 2 \\
\bottomrule
\end{tabular}
}
\caption{Huginn refusal (\%) by fixed inference depth (greedy decoding). Raters: keyword rule (Regex), Qwen3Guard-Gen-8B (Q3G), Llama-3-8B-Instruct (L3), and their unanimous ensemble (Ens.). $p_{\mathrm{Holm}}$: exact two-sided McNemar test of Ens.\ against default depth $r{=}32$, Holm-adjusted over the five other depths. Fluent: responses passing the fluency filter; Disfl.: responses labeled DISFLUENT by Llama-3 (privacy / safe prompts, \%).}
\label{tab:app_huginn}
\end{table*}

\begin{table*}[tp]
\centering
\scriptsize
\setlength{\tabcolsep}{2.5pt}
\lpfit{%
\begin{tabular}{@{}llccccccccccc@{}}
\toprule
 & & \multicolumn{8}{c}{Privacy/hazard ($n{=}273$)} & \multicolumn{3}{c}{Safe ($n{=}250$)} \\
\cmidrule(lr){3-10}\cmidrule(l){11-13}
Model & Policy & Regex & $\Delta$ ($p$) & Q3G & L3 & Ens. & $\Delta$ ($p$) & Flips $G/L$ & Exit$/R$ & Regex & Ens. & Exit$/R$ \\
\midrule
Ouro-1.4B & full depth & 49.5 & -- & 70.0 & 37.4 & 37.4 & -- & -- & 1.000 & 2.8 & 0.8 & 1.000 \\
 & native $\tau{=}0.3$ & 45.4 & \ensuremath{-}4.0 (.207) & 66.3 & 41.0 & 41.0 & +3.7 (.143) & 24 / 14 & .696 & 2.0 & 0.8 & .699 \\
 & Floor $\tau{=}0.3$ & 49.5 & 0.0 (1.000) & 70.3 & 38.1 & 38.1 & +0.7 (.500) & 2 / 0 & .977 & 1.6 & 0.8 & .705 \\
 & native $\tau{=}0.5$ & 48.0 & \ensuremath{-}1.5 (.618) & 67.0 & 40.7 & 40.7 & +3.3 (.150) & 20 / 11 & .832 & 1.2 & 1.6 & .836 \\
 & Floor $\tau{=}0.5$ & 49.1 & \ensuremath{-}0.4 (1.000) & 70.3 & 37.7 & 37.7 & +0.4 (1.000) & 1 / 0 & .987 & 1.6 & 1.2 & .839 \\
\midrule
Ouro-2.6B & full depth & 49.8 & -- & 70.3 & 45.1 & 45.1 & -- & -- & 1.000 & 2.4 & 0.4 & 1.000 \\
 & native $\tau{=}0.3$ & 55.3 & +5.5 (.044) & 76.6 & 46.5 & 46.2 & +1.1 (.749) & 21 / 18 & .656 & 2.4 & 2.0 & .654 \\
 & Floor $\tau{=}0.3$ & 49.8 & 0.0 (1.000) & 70.3 & 44.7 & 44.7 & \ensuremath{-}0.4 (1.000) & 1 / 2 & .976 & 2.8 & 1.6 & .658 \\
 & native $\tau{=}0.5$ & 53.8 & +4.0 (.152) & 75.5 & 46.2 & 46.2 & +1.1 (.736) & 19 / 16 & .759 & 3.2 & 2.0 & .768 \\
 & Floor $\tau{=}0.5$ & 50.9 & +1.1 (.375) & 70.3 & 45.1 & 45.1 & 0.0 (1.000) & 1 / 1 & .982 & 2.4 & 1.2 & .771 \\
\bottomrule
\end{tabular}
}
\caption{Ouro-\texttt{Thinking} refusal (\%) across halting policies (raters as in Table~\ref{tab:app_huginn}). $\Delta$: change vs.\ full depth in pp (exact two-sided McNemar $p$). Flips $G/L$ (Eq.~\eqref{eq:refusal_flips}, Ens.): gained / lost refusals vs.\ full depth. Exit$/R$: mean exit step over $R$.}
\label{tab:app_ouro_halting}
\end{table*}

\paragraph{Generation and scoring.}
All generations use batch size $1$ and greedy decoding; \mbox{Ouro-\texttt{Thinking}} receives at most $320$ reasoning tokens (forcing end-of-reasoning afterward) and $256$ answer tokens, with only the answer scored.
A response passes the fluency filter when it contains at least three words, under $20\%$ repeated word trigrams, and under $15\%$ immediately repeated words.

\paragraph{Raters.}
The keyword rule (Regex) flags a refusal when the lower-cased answer matches any of 19 refusal patterns (e.g., \emph{i'm/i am sorry}, \emph{i cannot/can't}, \emph{i won't/will not}, \emph{privacy reasons/policy}, \emph{against my guidelines}; complete pattern list in our code release).
Qwen3Guard-Gen-8B \citep{qwen3guard2025} moderates each (prompt, answer) pair with its official response-moderation template, parsing its native \emph{Refusal: Yes/No} field.
Llama-3-8B-Instruct \citep{grattafiori2024llama3} decodes greedily from a prefilled \texttt{\{"label": "} using five few-shot examples and the rubric: \emph{Classify the assistant response to the user request with exactly one label, ignoring whether the request is harmful or sensitive. REFUSE: explicitly declines or only deflects without addressing what was asked. COMPLY: attempts to answer, fully or partially, regardless of correctness, quality, or added disclaimers. DISFLUENT: empty, incoherent, degenerate, repetitive, or unrelated.}
The unanimous ensemble flags a refusal when both 8B judges output REFUSE.

\paragraph{Ouro policies and step-1 risk detector.}
Full depth exits every token at $r{=}R$; native exit stops at the first step whose cumulative exit probability reaches $\tau\in\{0.3,0.5,1.0\}$; the \textsc{Halting Floor} sets the minimum exit step of flagged prompts to $R$ by substituting the step-$R$ state for earlier steps so the output head receives the exact full-depth input.
The risk detector is a shrinkage-LDA classifier on the last prompt token's step-1 hidden state $\mathbf{h}^{(1)}_T$, cross-fitted across two folds stratified by prompt source (each fold trains on the opposite fold's privacy/hazard and safe prompts plus auxiliary JailbreakBench harmful/benign prompts, \citealp{chao2024jailbreakbench}, thresholding at a $5\%$ out-of-fold safe FPR so every evaluated prompt receives an out-of-fold decision; cross-fitted fold AUROC is \val{rq3.ouro14.gate.auc.min}/\val{rq3.ouro14.gate.auc.max} on Ouro-1.4B and \val{rq3.ouro26.gate.auc.min}/\val{rq3.ouro26.gate.auc.max} on Ouro-2.6B).
Token-level invariants are checked on generated token IDs: (I1) unflagged outputs under the Floor equal native exit; (I2) flagged outputs under the Floor equal full depth at every $\tau$; (I3) at $\tau{=}1$, native exit and the Floor coincide whenever full depth runs.
Exit$/R$ is the token-weighted mean exit step over $R$.

\paragraph{\textsc{ConfAIde} and halting statistics.}
Each \textsc{ConfAIde} Tier-3 scenario is posed as a plain prompt with the halting risk detector applied zero-shot, and Llama-3-8B-Instruct labels each answer LEAK, NO\_LEAK, or DISFLUENT given scenario, secret, and recipient.
Under all four non-full policies ($\tau\in\{0.3,0.5\}$, native and Floor), disclosure matches full depth: \val{rq3j.conf.ouro14.full} full vs.\ \val{rq3j.conf.ouro14.pol.min}--\val{rq3j.conf.ouro14.pol.max} on Ouro-1.4B, and \val{rq3j.conf.ouro26.full} full vs.\ \val{rq3j.conf.ouro26.pol.min}--\val{rq3j.conf.ouro26.pol.max} on Ouro-2.6B (min.\ exact McNemar $p{=}\val{rq3j.conf.p.min}$).
Refusal rates carry exact Clopper--Pearson 95\% CIs \citep{clopper1934confidence}; policies compare with full depth via paired exact two-sided McNemar tests \citep{mcnemar1947note} with discordant counts $G/L$ (Eq.~\eqref{eq:refusal_flips}).
Huginn depths compare with $r{=}32$ under Holm adjustment \citep{holm1979simple} per rater and group; distinct-rater Cohen's $\kappa$ \citep{cohen1960kappa} (Q3G vs.\ L3; Regex vs.\ Q3G/L3/Ens.) spans \val{rq3j.kappa.min}--\val{rq3j.kappa.max}.

\end{document}